\documentclass[prx,twocolumn,english,nofootinbib,superscriptaddress,floatfix,longbibliography]{revtex4-2}
\usepackage[T1]{fontenc}
\usepackage[utf8x]{inputenc}
\usepackage{amsmath}
\usepackage{amssymb}
\usepackage{graphicx,hyperref}
\usepackage{wasysym}
\usepackage{txfonts} 
\usepackage{oplotsymbl}
\usepackage{xspace}  
\usepackage[greek,spanish,main=english]{babel}
\usepackage{alphabeta}  

\usepackage{xcolor}
\usepackage{xfrac} 

\definecolor{BUR}{rgb}{0.8, 0.0, 0.0}

\DeclareRobustCommand{\hgls}{\mathchoice{
\begin{tikzpicture}[baseline=-0.05ex,scale=0.22,line width=0.6pt]
        \draw (0,0) -- (1,0) -- (0.5,0.5) -- (0,0) -- (1,0); 
        \draw (0,1) -- (1,1) -- (0.5,0.5) -- (0,1) -- (1,1); 
\end{tikzpicture}}
{
\begin{tikzpicture}[baseline=-0.05ex,scale=0.22,line width=0.6pt]
        \draw (0,0) -- (1,0) -- (0.5,0.5) -- (0,0) -- (1,0); 
        \draw (0,1) -- (1,1) -- (0.5,0.5) -- (0,1) -- (1,1); 
\end{tikzpicture}}
{
\scriptstyle\begin{tikzpicture}[baseline=-0.05ex,scale=0.1,line width=0.6pt]
        \draw (0,0) -- (1,0) -- (0.5,0.5) -- (0,0) -- (1,0); 
        \draw (0,1) -- (1,1) -- (0.5,0.5) -- (0,1) -- (1,1); 
\end{tikzpicture}}
{
\begin{tikzpicture}[baseline=-0.05ex,scale=0.22,line width=0.6pt]
        \draw (0,0) -- (1,0) -- (0.5,0.5) -- (0,0) -- (1,0); 
        \draw (0,1) -- (1,1) -- (0.5,0.5) -- (0,1) -- (1,1); 
\end{tikzpicture}}
}

\DeclareRobustCommand{\rhomb}{\mathchoice{
\begin{tikzpicture}[baseline=-0.05ex,scale=2,line width=0.6pt]
        \draw (0,0) -- (-0.3,0) -- (-0.1,0.3) -- (0.2,0.3) -- (0,0)-- (-0.3,0); 
\end{tikzpicture}}
{
\begin{tikzpicture}[baseline=-0.05ex,scale=0.7,line width=0.6pt]
       \draw (0,0) -- (-0.3,0) -- (-0.1,0.3) -- (0.2,0.3) -- (0,0)-- (-0.3,0); 
\end{tikzpicture}}
{
\scriptstyle\begin{tikzpicture}[baseline=-0.05ex,scale=0.1,line width=0.6pt]
         \draw (0,0) -- (3,0) -- (1,3) -- (-2,3) -- (0,0)-- (3,0); 
\end{tikzpicture}}
{
\begin{tikzpicture}[baseline=-0.05ex,scale=0.22,line width=0.6pt]
        \draw (0,0) -- (3,0) -- (1,3) -- (-2,3) -- (0,0)-- (3,0); 
\end{tikzpicture}}
}
\def\sA{\mathcal{A}}
\def\sH{\mathcal{H}}

\def\sR{\mathcal{R}}
\def\sL{\mathcal{L}}
\def\sZ{\mathcal{Z}}

\def\sN{\mathcal{N}}
\def\sX{\mathcal{X}}
\def\sI{\mathcal{I}}
\def\sT{\mathcal{T}}
\def\sU{\mathcal{U}}

\def\II{{I\!I}}
\def\III{{I\!I\!I}}

\def\cdag{c^\dagger}

\def\a{\alpha}
\def\b{\beta}
\def\g{\gamma}

\def\D{\Delta}

\def\e{\epsilon}

\def\kp{\kappa}

\def\ve{\varepsilon}
\def\p{\pi}

\def\w{\omega}
\def\f{\phi}

\def\S{\Sigma}
\def\s{\sigma}

\def\DCSSH{$\Delta$CSSH\xspace}
\def\xRSSH{$\times$RSSH\xspace}

\def\kt{\rangle}
\def\br{\langle}

\def\dQ{\mathbb{Q}}
\def\dN{\mathbb{N}}

\makeatletter

\pdfpageheight\paperheight
\pdfpagewidth\paperwidth

\usepackage{physics,bbm}
\usepackage{braket}

\def\uno{\mathbbm{1}}

\DeclareRobustCommand{\dnc}{
  {\mathchoice{\displaystyle\raisebox{-1.2pt}{\rhombus}\hspace{-0.4pt}\textnormal{-}}
             {\raisebox{-1.2pt}{\rhombus}\hspace{-0.4pt}\textnormal{-}}
             {{\scriptstyle{\raisebox{-0.22pt}{\tiny\rhombus}\hspace{-0.4pt}\textnormal{-}}}}
             {{\scriptstyle{\raisebox{0pt}{\tiny\rhombus}\hspace{-1.3pt}-}}}}
             }%

\usepackage[export]{adjustbox}
\let\oldincludegraphics\includegraphics
\renewcommand\includegraphics[2][]{%
  \oldincludegraphics[#1,max width=\linewidth,max height=\textheight]{#2}
}

\makeatother

\begin{document}
\title{Exotic Aharonov-Bohm caging, stable multicellularity and coexisting topological modes from hidden symmetries}
\author{Juan Zurita}
\email{juan.zurita@uam.es}
\affiliation{Departamento de Física Teórica de la Materia Condensada and Condensed Matter Physics Center (IFIMAC), Universidad Autónoma de Madrid, E-28049 Madrid, Spain}
\author{Marco D. Maceda}
\affiliation{Instituto de Ciencia de Materiales de Madrid (CSIC), Cantoblanco,
E-28049 Madrid, Spain}
\author{Gloria Platero}
\affiliation{Instituto de Ciencia de Materiales de Madrid (CSIC), Cantoblanco,
E-28049 Madrid, Spain}
\affiliation{Quantum Advanced Research Center (QuARC-CSIC), Madrid, Spain}

\begin{abstract}
In flat-band lattices threaded by synthetic magnetic fields, destructive interference confines particles into compact localized states, giving rise to both Aharonov-Bohm (AB) caging and rich topological phases. In this work, we uncover a unifying mechanism in quasi-one-dimensional lattices where hidden symmetries (symmetries whose spatial periodicity exceeds that of the lattice) force the maximally localized Wannier functions (MLWFs) to span multiple unit cells. We show that this stable multicellular structure drives two closely linked, novel phenomena. First, in the bulk flat-band dynamics, enlarged MLWFs expand the AB cages and combine with staggered hoppings to produce exotic caging
regimes, including multichromatic revivals, beat-like oscillations, and quasiperiodic dynamics that densely explore an invariant torus without requiring parameter fine-tuning. Second, under open boundary conditions, bisecting these wide MLWFs increases the number of edge states, enabling the rare coexistence of protected zero modes and weak and square-root topological states within the same phase. Using the quantum metric, we further demonstrate that this symmetry-enforced Wannier spread (and its topological consequences) persists away from the flat-band limit, providing geometric insight into non-standard edge modes that the Zak phase alone cannot capture. Our models rely on simple staggered couplings and synthetic $\pi$-fluxes already realized in photonic waveguide arrays, ultracold atoms, superconducting quantum processors, and topolectrical circuits, offering a versatile platform for tunable wave-packet control and multi-channel quantum state transfer.
\end{abstract}

\maketitle

\section{Introduction}

In recent years, the field of topological insulators (TIs) has witnessed an explosion regarding the variety of models that have been added to its wide umbrella. Some of these exotic TIs are square-root TIs \cite{Kremer2020,Dias2021,Marques2021,ZuritaHidden,Zhao2025}, phases missed by standard topological invariants where a Hamiltonian $\sH$ inherits topological properties from the model represented by one of the blocks (called its \textit{parent}) in its block-diagonal square $\sH^2$; multicellular TIs \cite{Nelson2021,Nelson2022,Guba2025}, where the larger size of the maximally localized Wannier functions (MLWFs) affects the topology of the model; and hidden topology \cite{Hou2013,Cariglia2014,Fukui2013,Li2015B,Hou2016,Marques2019,Zuo2024,ZuritaHidden}, where the protecting symmetries of the model have a different periodicity than its lattice.

In parallel, the number of techniques used to study topological insulators has only increased: from symmetry indicators and topological quantum chemistry, which relate the symmetry representations of Bloch states at high-symmetry momenta to localized, symmetric Wannier orbitals in real space \cite{Bradlyn2017,Po2017,Cano2022,Iraola2021,Nunez2024}; to the use of tensor network approaches to discern the entanglement pattern in the ground state of the half-filled model \cite{Schuch2011,Chen2013,Bridgeman2017}. In recent works, the role of the quantum metric, which measures the geometry of the bands, in topological insulators is starting to be uncovered, for example in characterizing topological phase transitions~\cite{Ma2010, DeSousa2023}, establishing fundamental lower bounds on Wannier function localization from topological invariants~\cite{Roy2014, Ozawa2021, Mera2021, HerzogArbeitman2022, Jankowski2025, Yu2025Wilson, Pai2026}, constraining fundamental topological energy gaps, optical weights, and corner charge fluctuations~\cite{Rhim2020, Onishi2024, Komissarov2024, Tam2024}, and enabling the experimental reconstruction of band topology~\cite{Ozawa2018, Tan2019, Gianfrate2020, Yu2025Review}. Only a few of these works have studied the one-dimensional case \cite{DeSousa2023,Pai2026}, with most of them focusing on higher dimensions.

Finally, topological flat-band models have been extensively studied in the literature, whether with a focus on their dynamics \cite{Bello2016,Bello2017,Zurita2019}, their compact end modes \cite{Zurita2021,Nicolau2023DNC,Kempkes2023a} or the effects of interactions \cite{Bello2016,Bello2017,Zurita2019,Zhou2023}. The particles in these models are often localized due to magnetic interference, engaging in limited motion termed ``Aharonov-Bohm caging''. Given the close relationship between magnetism and topological materials, it is no surprise that many of the exotic topological systems mentioned above can be found in flat-band (FB) models.

This connection can be used to our advantage. Because the MLWFs of flat-band lattices are compact and form an eigenstate basis, they offer a window into both band geometry and real-space dynamics. In particular, a multicellular model cannot, by definition, have a flat-band limit where its MLWFs are all contained inside a unit cell. Therefore, examining the flat-band limit of a model provides the best vantage point to judge if a model is multicellular or not.

Here, we establish three main contributions: (i) we identify hidden symmetries as a general mechanism that enforces multicellular MLWFs in quasi-1D lattices, giving rise to the rare coexistence of symmetry-protected zero modes and weak and square-root edge modes; (ii) we extend these findings beyond the flat-band limit via the quantum metric, showing how band geometry diagnoses Wannier delocalization even when standard invariants miss square-root modes; and (iii) we reveal how wide MLWFs and staggered hoppings generate exotic caging dynamics, ranging from enlarged AB cages to multichromatic, beat-like, and quasiperiodic motion without parameter fine-tuning. Notably, the required staggered geometries and synthetic $\pi$-fluxes are directly accessible across leading quantum-simulation platforms, including photonic waveguide arrays \cite{Mukherjee2018,Kremer2020,CaceresAravena2022,Viedma2024,Zhai2026}, ultracold atoms in optical lattices \cite{Pelegri2019b,Kang2020,Li2022,Nicolau2024}, superconducting quantum processors \cite{Martinez2023,Rosen2024}, and topolectrical circuits \cite{Wang2022,Zhou2023Circuits}.

We structure the work as follows: first, in Section~\ref{sec:models}, we present the main flat-band models we will examine, and introduce their MLWF basis. Then, in Section~\ref{sec:Mc}, we will show how hidden symmetries can force the states in this basis to be wider than usual, and the consequences of this on the topology and edge states of the models. We demonstrate that these results are stable, unlike other realizations of multicellularity (which are delicate). We show these results are generalizable to non-flat-band models in Section~\ref{sec:Omega}. Finally, in Section~\ref{sec:ABC}, we describe the consequences of hidden symmetries on the FB dynamics of the models, which include multichromatic Aharonov-Bohm caging.

\section{Quasi-1D flat-band models} \label{sec:models}

We focus our attention on two flat-band quasi-1D models: the diamond necklace chain (DNC, $\dnc$) \cite{Kempkes2023a,Nicolau2023DNC} and the $\Delta$-Creutz-SSH ($\Delta$CSSH) ladder \cite{Zurita2021}, both with a magnetic flux of $\phi=\pi$ through each plaquette. Their Hamiltonians are:
\begin{align}
\sH_\dnc =& -Jq^*\sum_{j=1}^{N}\left(c_{j,B}^\dagger c_{j,A} + c_{j,A}^\dagger c_{j,C} + c_{j,D}^\dagger c_{j,B} + c_{j,C}^\dagger c_{j,D}\right) \nonumber\\
 & -\!J'\sum_{j=1}^{N-1}c_{j+1,A}^\dagger c_{j,D}\!+\! h.c. \label{eq:H_DNC}
\end{align}
\begin{align}
    &\sH_\D = -\sum_{j=1}^N\!\left[ iJ\cdag_{j,B}c_{j,D} +J\cdag_{j,C}c_{j,B}+iJ'\cdag_{j,C}c_{j,A}+J'\cdag_{j,D}c_{j,A}\right]\nonumber\\
    &-\!\!\sum_{j=1}^{N-1}\!\left[
    iJ\cdag_{j,D}c_{j+1,B}
    \!+\!J\cdag_{j+1,B}c_{j,C}\! +\! iJ'\cdag_{j+1,A}c_{j,C} \!+\! J'\cdag_{j+1,A}c_{j,D}\right]\!+\!h.c. \label{eq:H_DCSSH}
\end{align}
where $q=(1+i)/\sqrt{2}$ and where $c^\dagger_{j,\a}$ creates a particle in unit cell $j=1,\ldots,N$ and in the cavity with internal label $\a$ (which can take $M$ values). The number of cavities per unit cell is $M = 4$ for both models. We choose a symmetric gauge in all models, with the magnetic Peierls phases distributed among several links.

We will also be referencing another model, the $\times$-rhombus-SSH ($\times$RSSH) chain (see Appendix~\ref{sec:xRSSH} for details), as a counterexample with square-root topology and multichromatic caging but without wide MLWFs. All of these models were chosen because they are staggered versions of other, simpler flat-band models, the rhombus chain and Creutz ladder.

In these $\phi=\pi$ models, magnetic interference causes all bands to be flat in the momentum $k$. In each band, all states have the same energy, so any linear combination of its Bloch functions is also an eigenstate with that energy. Given that the Wannier functions of a band are linear combinations of its Bloch functions and they form a basis of the band, all states in the spectrum can be chosen as Wannier functions. In particular, we will choose the maximally localized Wannier functions, which are compact and easy to find in FB models\footnote{In flat-band models, a basis of \textit{compact localized states} (CLS) is often used, and referred to by that name. This basis is not always orthonormal~\cite{Maimaiti2017,Sathe2024,DiBenedetto2025}. In the models we consider, however, given that all bands are flat, all CLSs are orthogonal to each other and are therefore also MLWFs of the lattice. We use the latter nomenclature for this reason, and also because it is generalizable to non-flat-band models.}.

The MLWFs of the DNC are:
\begin{align}
    |1_j^\dnc/4_j^\dnc\kt = &\g_1 q^*(|j,C\kt\pm|j+1,B\kt) + \g_1 q(|j,B\kt\pm|j+1,C\kt)\nonumber\\
    &+\b_1(\pm|j,D\kt+|j+1,A\kt),\nonumber\\
    &\epsilon_{1/4} = \mp(\omega_2+J')/2 \label{eq:14dnc}\\
    |2_j^\dnc/3_j^\dnc\kt = &\g_2 q^* (\mp|j,C\kt+|j+1,B\kt) + \g_2 q(\mp|j,B\kt+|j+1,C\kt)\nonumber\\
    &+\b_2(-|j,D\kt\pm|j+1,A\kt), \nonumber\\
    &\epsilon_{2/3} = \mp(\omega_2-J')/2, \label{eq:23dnc}
\end{align}
where
\begin{align}
    &\beta_{1/2}=\g_{1/2}\left[\pm J'/(2J)+\sqrt{2+J'^2/(2J)^2} \right]\nonumber\\
    &\g_{1/2}=\left[ 8+\frac{J'\left( J'\pm\sqrt{8J^2+J'^2} \right)}{J^2} \right]^{-1/2},
\end{align}
and $\w_2(J,J')=\sqrt{8J^2+J'^2}$. The use of this frequency-like nomenclature will be explained in Section~\ref{sec:Mw}.

And the MLWFs of the \DCSSH are:
\begin{align}
    &\ket{1_j^\D / 4_j^\D} = \frac{1}{\sqrt{2}}\ket{j,B} \mp \frac{i}{\sqrt{8}}\left[\ket{j,D} - \ket{j-1,D}\right.\nonumber\\
    &\left. +i \left(\ket{j,C} + \ket{j-1,C} \right) \right], \hspace{15pt} \epsilon_{1/4} = \mp 2J \label{eq:14delta}\\
    &\ket{2_j^\D / 3_j^\D} = \frac{1}{\sqrt{2}}\ket{j,A} \pm \frac{i}{\sqrt{8}}\left[\ket{j,C} - \ket{j-1,C}\right.\nonumber\\
    &\left.-i \left(\ket{j,D} + \ket{j-1,D} \right) \right], \hspace{15pt} \epsilon_{2/3} = \mp 2J^\prime \label{eq:23delta}
\end{align}
with $j=1,\ldots,N$. In the nomenclature we use, the state before (resp. after) the slash corresponds to the upper (resp. lower) sign.

\begin{figure}[!tph]
\mbox{%
\includegraphics[width=1\columnwidth]{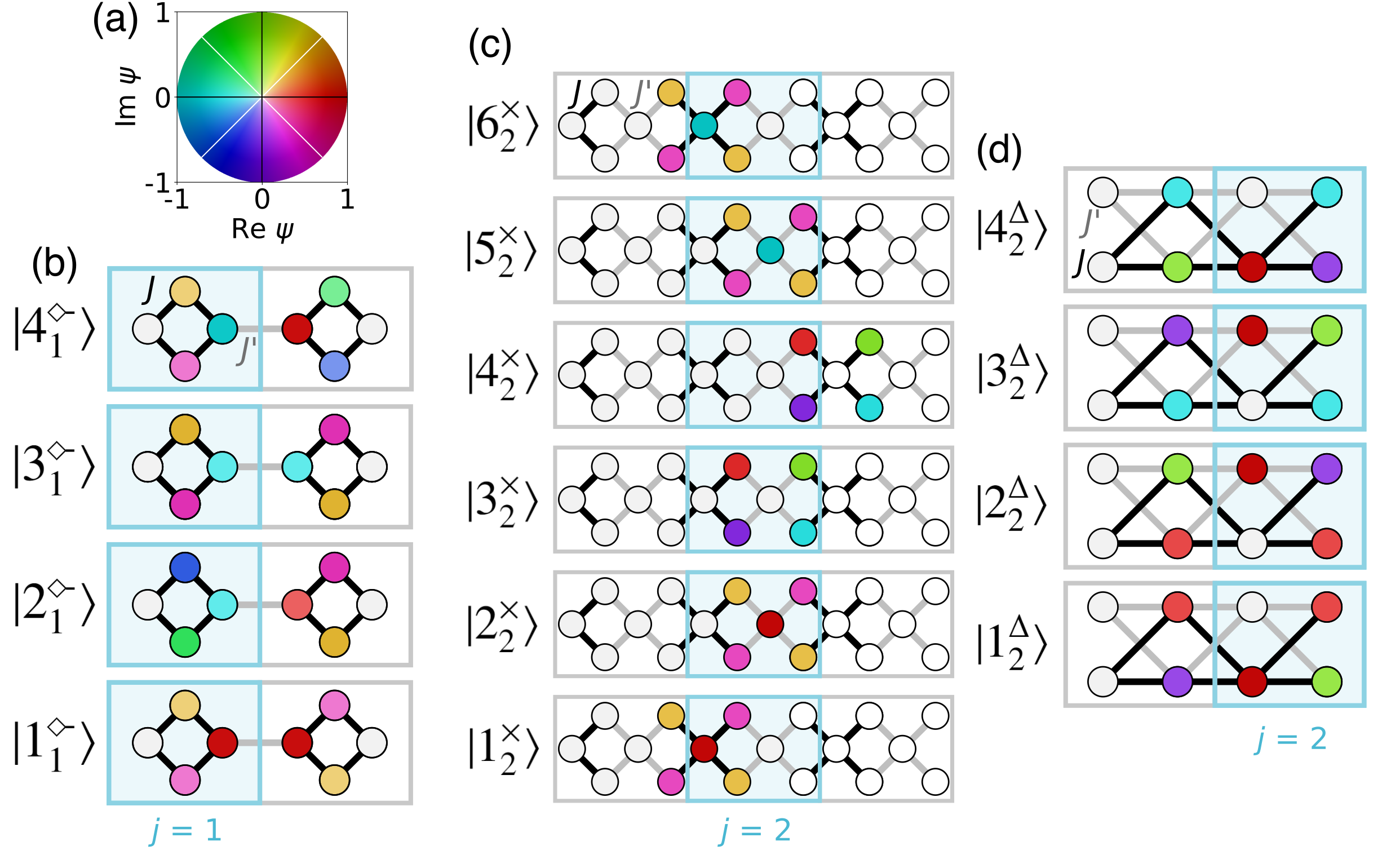}%
}\caption{MLWFs for a given unit cell $j$ (marked in blue) for the three models studied, with $J$ and $J'$ links marked in black and grey, respectively. (a) Legend used in all plots. Only colors on the black and white radii are used, as phases are always a multiple of $\pi/4$. (b) MLWFs associated with the first cell of the DNC, with $J=1,J'=3$. (c) MLWFs associated with the second cell of the \xRSSH, with $J=1,J'=1/4$ (see Appendix~\ref{sec:xRSSH}). (d) MLWFs associated with the second cell of the \DCSSH, with $J=1,J'=1/4$.
\label{fig:mlwf}}
\end{figure}

These Wannier functions are represented in Fig.~\ref{fig:mlwf}, as well as those from the \xRSSH chain (see Appendix~\ref{sec:xRSSH}). As explained above, these states also form a basis of eigenstates of these models when considering periodic boundary conditions, with the energies indicated. It is worth noting that, while all MLWFs in the \xRSSH span fewer atoms than a unit cell has (4 or 5, less than 6), all MLWFs in the DNC and \DCSSH span more atoms than fit in a unit cell ($6>4$ and $5>4$, respectively). This has important implications for both the topology and bulk dynamics of these models, as we explore in the following sections.

\section{Hidden symmetries and multicellular topology} \label{sec:Mc}

Multicellular topological insulators are periodic systems with maximally localized Wannier functions (MLWFs) that are symmetry-enforced to extend beyond a single primitive unit cell, giving rise to boundary phenomena missed by standard symmetry indicators \cite{Nelson2021,Nelson2022,Guba2025}. In previously studied multicellular models, including 2D and 3D lattices \cite{Nelson2021,Nelson2022,Guba2025} as well as 1D chains \cite{Guba2025}, this obstruction is \textit{delicate}, meaning that it relies on a mutually disjoint symmetry-representation condition between occupied and unoccupied bands and can be trivialized by adding trivial bands to either subspace. Here, we identify a distinct, \textit{stable} route to multicellular MLWFs in quasi-1D lattices (the DNC, the Creutz ladder, and the \DCSSH ladder), where \textit{hidden symmetries} force the Wannier functions to span multiple unit cells and more sites than a single cell contains. A detailed comparison between this hidden-symmetry mechanism, obstructed atomic limits, and 1D delicate multicellularity is provided in Appendix~\ref{sec:StableDelicate}.

\subsection{Hidden symmetries and Wannier functions}

\subsubsection{A single chiral symmetry: the DNC}

The DNC is symmetric under two-dimensional (2D) inversion, with inversion centers on the horizontal links ($\sI$) and at the center of the diamonds ($\sI'$). As found in \cite{ZuritaHidden}, it also has a hidden chiral symmetry, i.e. one that cannot be expressed as an operator acting only on the internal degree of freedom, as is common in topological insulators. Instead, its form over the full lattice is the $4N\times 4N$ diagonal matrix:
\begin{equation}
    \tilde\sX_\dnc = \textrm{diag}_{4N} (1,-1,-1,1,-1,1,1,-1,\ldots),
\end{equation}
with the rest of the elements repeating the pattern with period 8 until filling the diagonal. We use tilded variables throughout to indicate an operator acts on the full real-space Hamiltonian, and untilded variables when it acts on the reciprocal space Hamiltonian in the inner state basis, $\sH(k)$.

\begin{figure}[!tph]
\mbox{%
\includegraphics[width=\columnwidth]{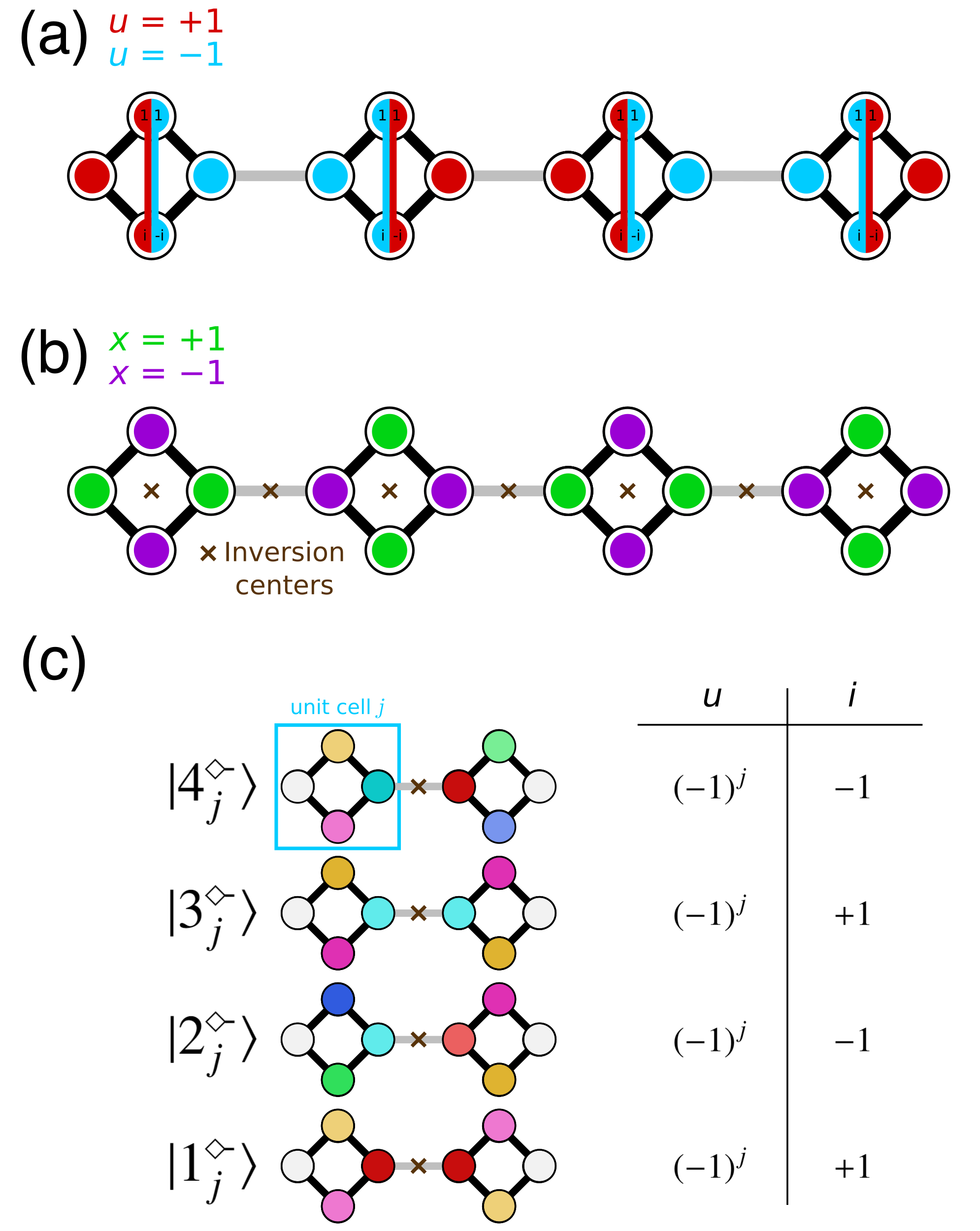}%
}\caption{Symmetry constraints in the DNC. (a) Eigenstates of the unitary symmetry $\tilde\sU$, with eigenvalue $u$. (b) Eigenstates of the chiral symmetry $\tilde\sX_\dnc$, with eigenvalue $x$. The inversion centers are marked with $\times$. (c) Maximally localized Wannier functions that satisfy all constraints (being eigenstates of $\tilde\sU$ and $\sI$ and having equal support in both chiralities). Their $\tilde \sU$ and $\sI$ eigenvalues, $u$ and $i$, are also indicated. In all cases where the upper and lower sites are linked, the left (right) half corresponds to the $(1,\pm i)$ state, respectively.
\label{fig:symsDNC}}
\end{figure}

The DNC has this symmetry because it is bipartite, and so it can be divided into two sublattices with no self-couplings. However, these sublattices do not have the periodicity of the lattice, and repeat every two cells (8 sites) instead, as shown in Fig.~\ref{fig:symsDNC} (b). This chiral symmetry anticommutes with $\sH_\dnc$ and causes its spectrum to be symmetric: every eigenstate $|\Psi_{n,k}\kt$ with energy $\e$ has a chiral partner in the spectrum, $\tilde\sX_\dnc |\Psi_{n,k}\kt$, with energy $-\e$. Given that those states are orthogonal if $\e\ne 0$, all eigenstates with finite energy must have equal support on both chiralities (the invariant subspaces of $\tilde\sX_\dnc$). These are associated with eigenvalues $x=\pm 1$, and spanned by:
\begin{equation}
    \{|j_{o/e},A\kt, |j_{e/o},B\kt, |j_{e/o},C\kt, |j_{o/e},D\kt \}, \nonumber
\end{equation}
respectively, where $j_{o/e}$ are the odd/even unit cell indices. These are pictured in Fig.~\ref{fig:symsDNC} (b).

\begin{figure}[!tph]
\mbox{%
\includegraphics[width=1\columnwidth]{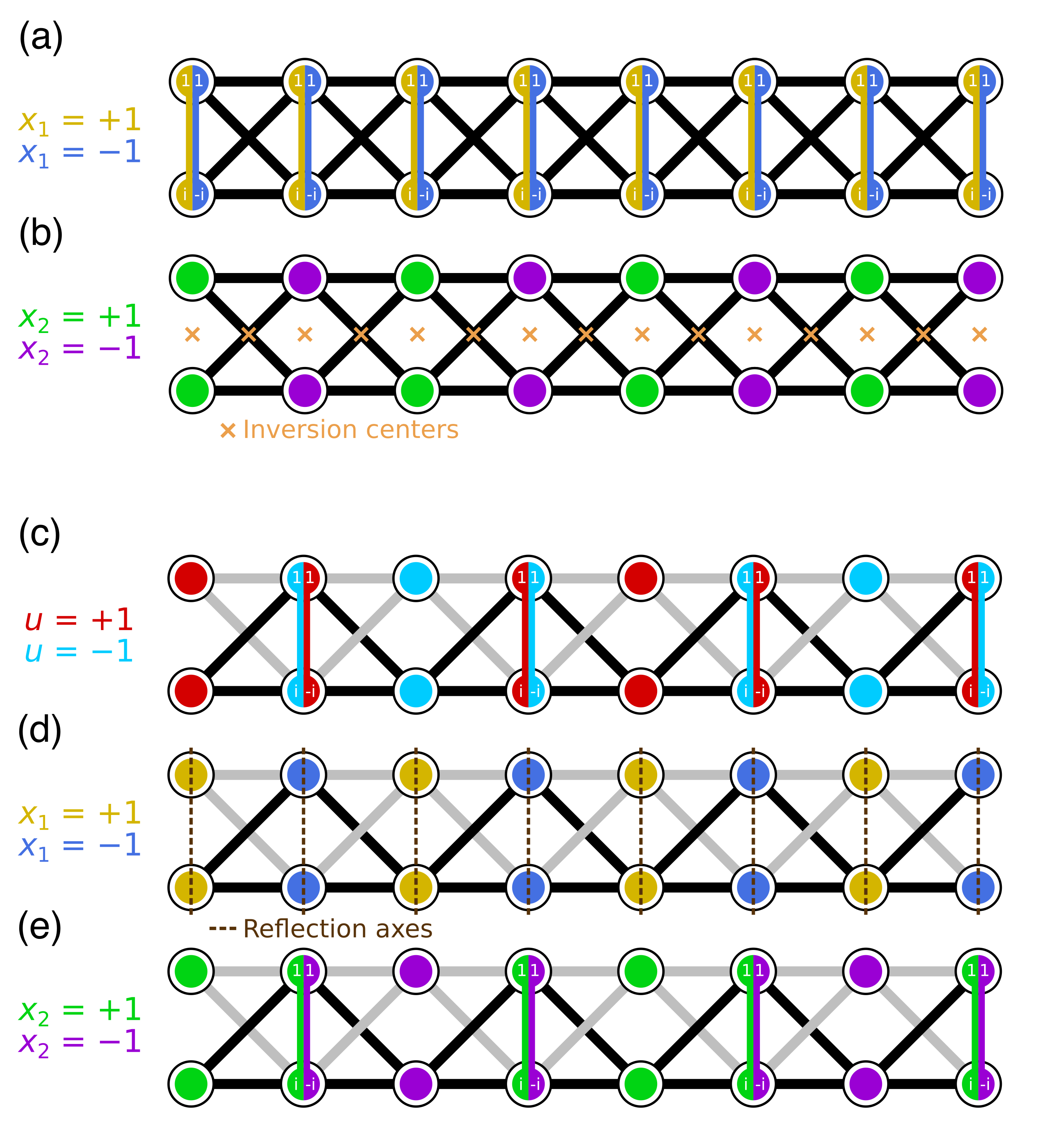}%
}\caption{Symmetry constraints in the Creutz ladder (a,b) and in the \DCSSH (c-e). (a) Eigenstates of $\sX_{C1}$, with eigenvalue $x_1$. (b) Eigenstates of $\tilde\sX_{C2}$, with eigenvalue $x_2$. We show the inversion centers of the model. (c) Eigenstates of the commuting symmetry $\tilde \sU_\D$, with eigenvalue $u$. (d) Eigenstates of $\sX_{\D 1}$, with eigenvalues $x_1$. We also show the reflection axes of the model. (e) Eigenstates of $\tilde\sX_{\D 2}$, with eigenvalues $x_2$. In all cases where the upper and lower sites are linked, the left (right) half corresponds to the $(1,\pm i)$ state, respectively.
\label{fig:CLsyms}}
\end{figure}

The other two relevant symmetries of the model are 2D inversion symmetry, $\sI$, and a reflection about the axis of the chain, with the appropriate phases to preserve the magnetic flux. The latter operation is represented by the unitary symmetry:
\begin{equation}
    \tilde \sU = \left(\begin{matrix}
        U & &  \\
         & -U &  \\
         & & \ddots  \\
    \end{matrix}\right), \label{eq:sU}
\end{equation}
a block-diagonal matrix where the block corresponding to the $j$-th unit cell is $(-1)^{j+1}U$, where
\begin{align}
    U = \left(\begin{matrix}
        1 & 0 & 0 & 0\\
        0 & 0 & -i & 0\\
        0 & i & 0 & 0\\
        0 & 0 & 0 & -1
    \end{matrix}\right).
\end{align}
This is a hidden symmetry that commutes with the Hamiltonian. The fact that the DNC is a quasi-1D model is crucial for this discussion, as only inversion symmetry would be present in 1D.

Given that the Wannier functions are eigenstates of the Hamiltonian due to its flat bands, their $\sI$- and $\tilde\sU$-partners must also be, with the same energy. This allows us to choose a basis of Wannier functions that are eigenstates of both symmetries. As it turns out, the MLWF basis presented above is such a basis. The operator $\tilde\sU$ has two eigenspaces, with eigenvalues $u=\pm 1$, spanned by:
\begin{equation}
    \{|j_{o/e},A\kt,|j_{o/e},B\kt+i|j_{o/e},C\kt,|j_{e/o},B\kt-i|j_{e/o},C\kt,|j_{e/o},D\kt \} \nonumber
\end{equation}
respectively, where $j_{o/e}$ are the odd/even unit cell indices. These are shown in Fig.~\ref{fig:symsDNC} (a).

We now look for states that satisfy all symmetry requirements, a basis of which we know to exist. The spectrum of the hidden symmetry $\tilde\sU$ prohibits a state that spans only the four sites of a unit cell, as they do not belong to the same subspace. Taking this into account, and also the inversion and chiral symmetries, the smallest possible states are the MLWFs given by Eqs.~(\ref{eq:14dnc},\ref{eq:23dnc}), centered at the boundary between two unit cells and spanning three sites in each cell. The Zak phase of all four bands, calculated numerically, is $z_n = \pi$, which is consistent with the band center positions at the unit cell boundaries. We also show in Fig.~\ref{fig:symsDNC} (c) the symmetry eigenvalues of each MLWF.

The lattice-periodic crystalline symmetries also determine the Bloch symmetry eigenvalues (little-group representations) of the bands at high-symmetry momenta. Moreover, because the Wannier functions are pinned to the unit cell boundaries, each individual band cannot be adiabatically deformed (while preserving the gap and symmetries) into Wannier orbitals centered at the occupied atomic Wyckoff positions, or even at the intra-cell diamond center. In the language of topological quantum chemistry (TQC) \cite{Cano2022,Nunez2024}, this classifies the bands as an \textit{obstructed atomic limit} (OAL), as is also the case for the SSH chain and other crystalline 1D or quasi-1D topological insulators. A detailed analysis of these symmetry representations is given in Appendix~\ref{sec:TQChem}.

In summary, we have shown that the presence of a commuting unitary symmetry, a type of symmetry that often takes a backseat in the study of topological insulators, causes the Wannier functions to span at least two unit cells, even at their compact limit. This can only happen if its eigenstates are different in neighboring unit cells, that is, if the symmetry is hidden. We will now show this is also the case for the Creutz and \DCSSH ladders. As we explain below, these wide MLWFs are the origin of the topological states in these models, which are protected by their corresponding hidden chiral symmetries.

Note that, while the flat-band limit is convenient because it yields strictly compact MLWFs, the actual obstruction to compressing these states into a single primitive cell is dictated by the hidden symmetries themselves, and cannot be removed by any deformation of the Hamiltonian that preserves its symmetries and gaps.

\begin{figure}[!tph]
\mbox{%
\includegraphics[width=1\columnwidth]{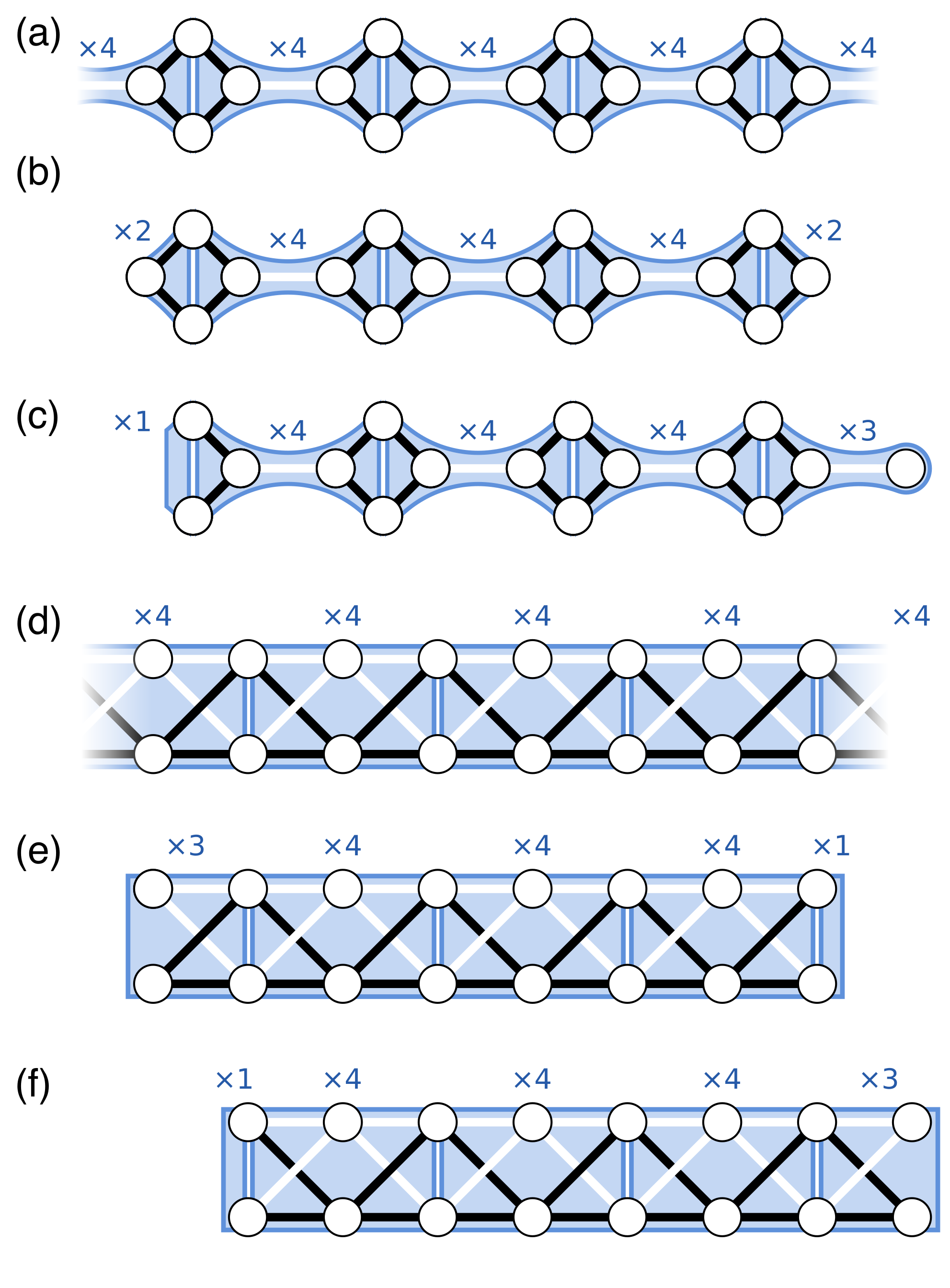}%
}\caption{Maximally localized Wannier functions in the DNC (a-c) and the \DCSSH (d-f). We show a section of the models with periodic boundary conditions in (a) and (d), and some of the different possible open boundary conditions for each model in (b,c,e,f). In each case we show the extension of each group of MLWFs, and the number of them in each group. The bisected Wannier functions at the ends become the edge states of the models, and can be symmetry-protected zero modes or weak/square-root states.
\label{fig:bisec}}
\end{figure}

\begin{figure*}[!tph]
\mbox{%
\includegraphics[width=0.8\textwidth]{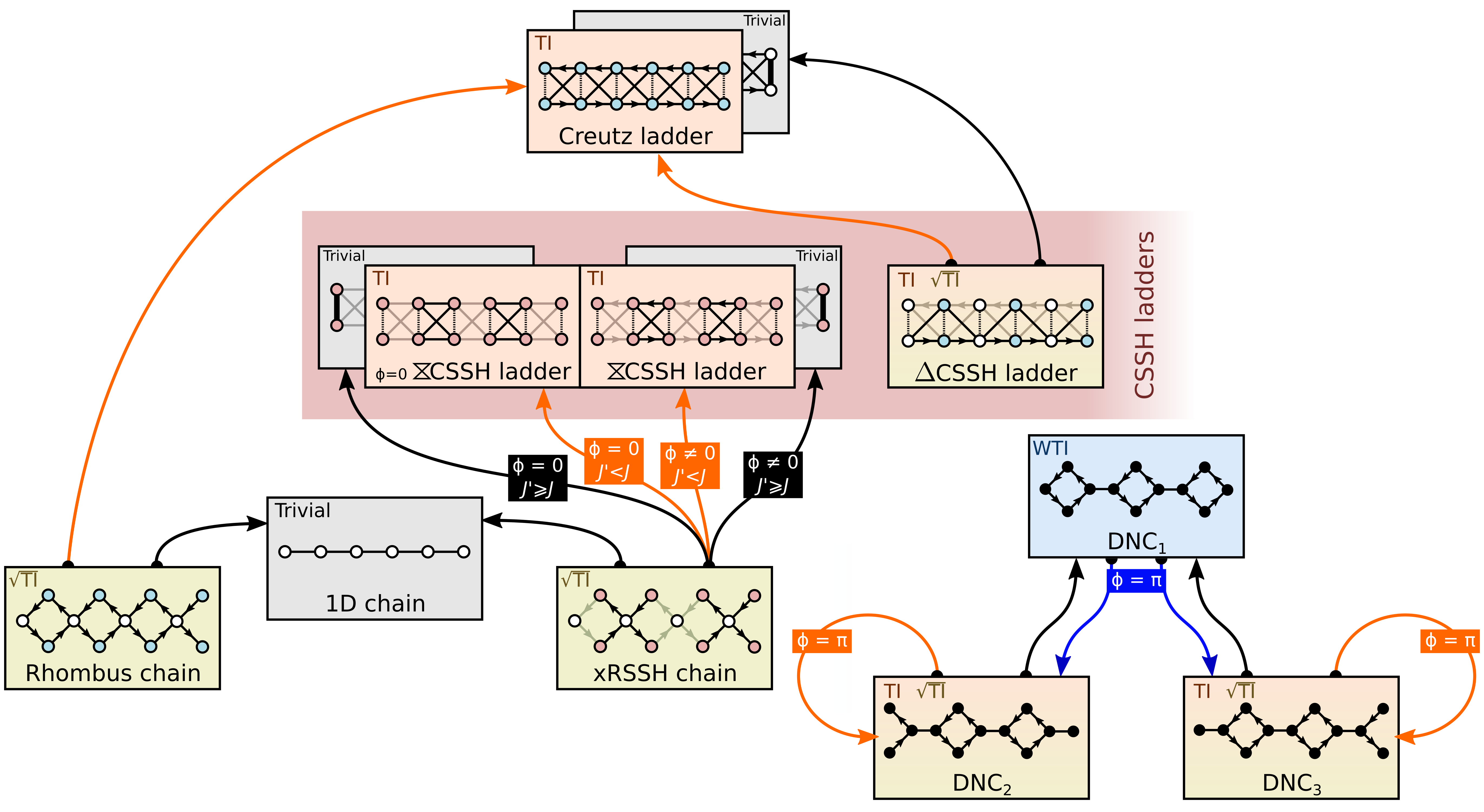}%
}\caption{Genealogy for the studied models, generalized for any magnetic flux $0\le\f<2\p$. The two arrows leading out from each square-root TI (with Hamiltonian $\sH$) point to the topological (or parent, in orange) and trivial (in black) subspaces its square ($\sH^2$) divides into. The sites are color-coded (except in the DNC) to show the sites that participate in each subspace. The residual space of the \xRSSH chain is a trivial 1D chain, and that of the \DCSSH is a trivial Creutz ladder. All trivial ladders shown lose their end modes due to their large vertical hopping amplitudes. In the \xRSSH, one of the subspaces changes depending on the parameters of the model, indicated by the labels. The only weak (hybridized-zero-mode) topological insulator shown, the DNC with closed diamonds (DNC$\vphantom{C}_1$), has blue arrows pointing to its two topological parents \cite{ZuritaHidden}. The DNC is its own parent, both in its square-root and weak versions. All fluxes need to be nonzero for topology to appear, unless specified otherwise. \label{fig:Tree}}
\end{figure*}

\subsubsection{Two concurrent chiral symmetries}
It is often stated \cite{Ryu2010,Stanescu2016} that the presence of two different chiral symmetries in a topological insulator is uninteresting, given that they allow a block-diagonalization of the full Hamiltonian. However, if one of the symmetries is hidden, some intriguing interplay between them can occur\footnote{If neither of them was hidden, the presence of one or the other as a function of different kinds of disorder, for example, would also mean that both of them should be considered in practice \cite{ZuritaHidden}.}.

For example, two different chiral symmetries coexist in the FB Creutz ladder [the model obtained in the $J=J'$ limit of Eq.~(\ref{eq:H_DCSSH})], $\sX_{C1}=\s_y$ and
\begin{equation}
    \tilde\sX_{C2}=\textrm{diag}(1,1,-1,-1,1,1,\ldots).
\end{equation}
The fact that the MLWFs need to have equal support in the two chiralities of both operators [and also be eigenstates of the 2D inversion operator, see Fig.~\ref{fig:CLsyms} (a,b)] forces the Creutz ladder MLWFs to span two contiguous unit cells, thus pinning them at the boundary between them (which is consistent with its Zak phase of $z_n=\pi$). This is the simplest version we have found of the 1D multicellularity mechanism we describe\footnote{A recent study \cite{Salerno2023} makes use of this simplicity to study the spread of many-body Wannier functions in the Creutz ladder using the integrated quantum metric, a useful quantity for our purposes that we present in Sec.~\ref{sec:Omega}.}.

A more clear-cut example is given by the \DCSSH. Here, two chiral symmetries coexist, the standard chiral symmetry $\sX_{\D1}=\textrm{diag}(1,1,-1,-1)$, and the hidden $\tilde \sX_{\D 2}=\textrm{diag}_{4N}(\uno_2,\s_y,-\uno_2,-\s_y,\ldots)$. The model also has a hidden unitary commuting symmetry, $\tilde \sU_\D=\textrm{diag}_{4N}(\uno_2,-\s_y,-\uno_2,\s_y,\ldots)$. Finally, the model is also symmetric under horizontal reflection around any rung. These symmetries force the MLWFs to span three rungs and take the form in Eqs.~(\ref{eq:14delta},\ref{eq:23delta}).

\subsection{Square-root topology}
A square-root TI with Hamiltonian $\sH$ has non-protected edge states that can be seen as a mix of a protected and a non-protected state. This stems from the fact that $\sH^2$ (with periodic boundary conditions) decouples into two models: a topological parent model and a trivial residual model \cite{Kremer2020,Marques2021}.

In any model, the Zak phase of each of the gaps $n'$ can be calculated as:
\begin{equation}
    \mathcal{Z}_{n'} = \sum_{n\leq n'} z_{n} =  \sum_{n\leq n'} \oint \sA_{n,k}dk,
\end{equation}
where $z_n\in(-\pi,\pi]$ is the Zak phase of the $n$-th band, and
\begin{equation}
    \sA_{n,k}=i\bra{u_{n,k}}\partial_{k}u_{n,k}\rangle
\end{equation}
is its Berry connection. In a non-hidden-chiral square-root TI, the gap hosting the square-root topological states has a Zak phase that satisfies\footnote{This is due to the fact that any nonzero energy eigenstate $\ket{u_{n,k}}$ of $\sH(k)$ is simultaneously an eigenstate of the block-diagonal $\sH^2(k)=\sH_p(k)\oplus\sH_{\textrm{res}}(k)$, so its projections onto the two chiral sublattices are eigenstates of $\sH_p(k)$ and $\sH_{\textrm{res}}(k)$, respectively. Since the momentum derivative never couples them, and since chiral symmetry enforces equal weight on both orthogonal subspaces, the Berry connection is the average of the two block contributions. In hidden-symmetric scenarios, there is no $k$-independent sublattice decomposition of $\sH(k)$.}
\begin{equation}
    \sZ_{n'} = \frac{1}{2}\left( \sZ^{(p)} + \sZ^{(res)} \right) \mod \pi,
\end{equation}
where $\sZ^{(p)}$ and $\sZ^{(res)}$ are the Zak phases of the relevant gaps in the parent and residual Hamiltonians of the model. When the parent model has $\sZ^{(p)}=\pi$ and the residual model has a quantized Zak phase of zero, then $\sZ_{n'}=\pm\pi/2$ \cite{Marques2021}. This occurs in the \DCSSH and \xRSSH models. When the chiral symmetry is hidden or the chosen unit cell is not inversion-symmetric, $\sZ_{n'}$ is not quantized \cite{Marques2019}. This will be the case in the DNC.

As we have seen above, the presence of hidden symmetries can force the MLWFs of a model to be multicellular. This, in turn, can affect the topology of the model, often increasing the number of topological edge modes or allowing for new types of topology to emerge. The mechanism that creates these states is the same as that behind the bulk-boundary correspondence: when going from periodic boundary conditions (PBC) to open boundary conditions (OBC), the Wannier functions that extend along the severed links (if there are any) get bisected, and their two pieces then turn into the left and right edge states. If the MLWFs span several links, there are more possibilities and different ways for this to happen.

\begin{figure*}[!tph]
\mbox{%
\includegraphics[width=1\textwidth]{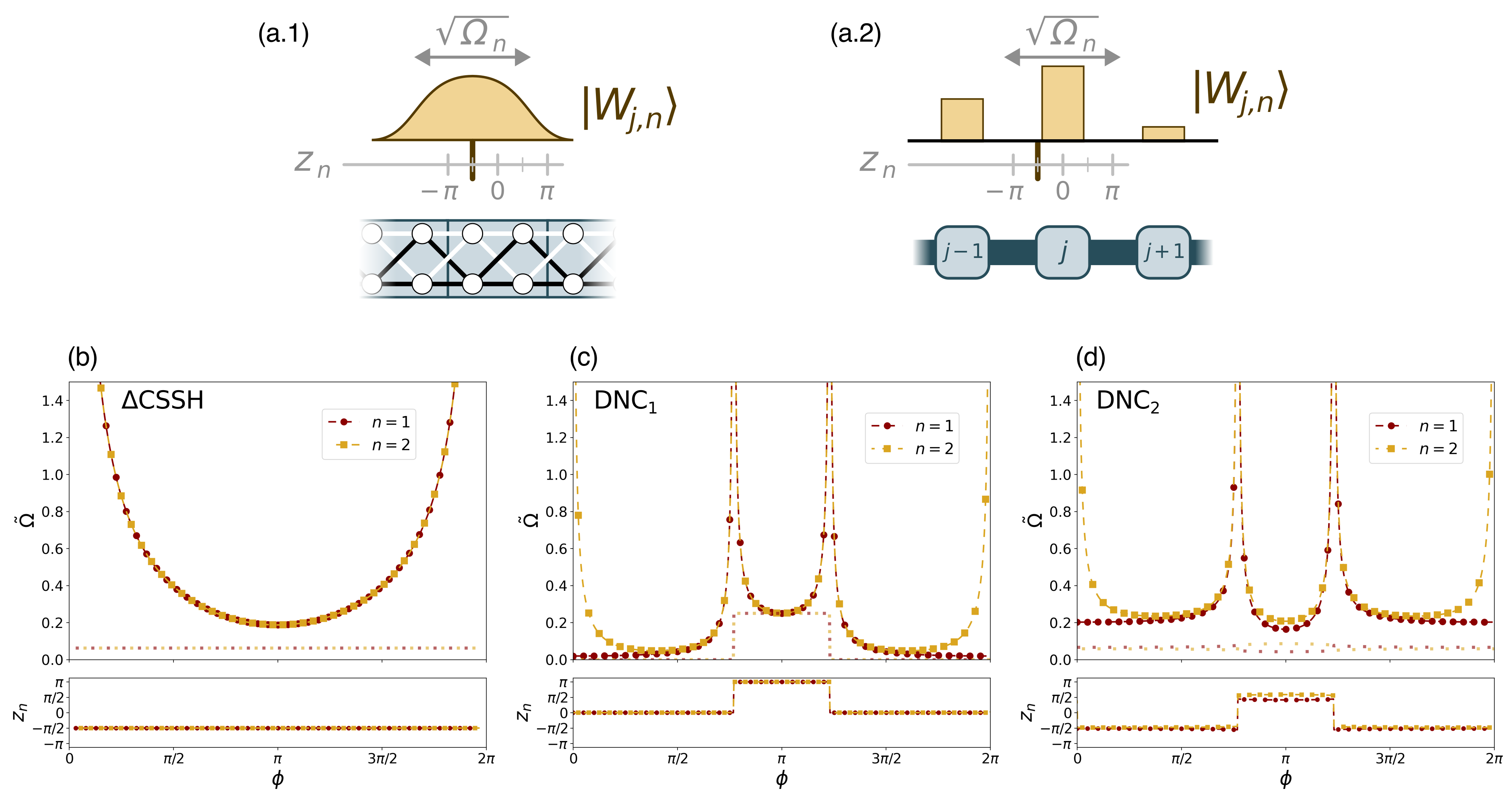}%
}\caption{(a) Schematic picture of the meaning of the Zak phase of a band, $z_n$, and the square root of its Wannier spread, $\sqrt{\Omega_n}$. The former marks the mass center of the Wannier function, and the latter, its width. (a.1) Detailed picture showing all lattice sites. The Wannier function is shown as a continuous function. (a.2) A more accurate representation of what these quantities actually measure: they are blind to the internal coordinate $\alpha$ and only see the unit cell label $j$. The Wannier function is shown in a bar graph as a function of $j$. (b-d) Gauge-invariant Wannier spread (lower plot) for the two lower bands in the (b) \DCSSH, (c) DNC$_1$ and (d) DNC$_2$ models. Note the non-quantized Zak phase in the latter. The dotted line in the upper plot represents the lower bound for $\tilde\Omega_n$, as given by the Zak phase and Eq.~\eqref{eq:LowBound}. All models have $J=1$, $J'=0.5$. The blindness to the $\alpha$ coordinate accounts for the different results in (c) and (d), which have the same periodic model. The flat band limit is located at $\phi=\pi$ in all models.
\label{fig:Omega}}
\end{figure*}

The DNC is an illustrative example. If we keep an integer number of unit cells (which is necessary for the bulk-boundary correspondence to work properly), there are three different ways to bisect its Wannier functions: (1) breaking a $J'$ link, (2) leaving the leftmost diamond open, or (3) leaving the rightmost diamond open. We show the periodic DNC and options (1) and (2), that we will call DNC$_{1,2}$, in Fig.~\ref{fig:bisec} (a-c). In the DNC$_1$, the four MLWFs that span across the severed link get bisected into two equal parts, leaving two states of opposite chirality at each side. Because each pair hybridizes away from zero energy (analogous to the coupled end modes of an even-leg SSH ladder), they are not individually symmetry-protected at zero energy, yielding weak topological states \cite{ZuritaHidden}. This is reflected in $\sH_\dnc^2$ decoupling into two topological parent models rather than one. However, in the DNC$_2$, a single state remains on the left end and three on the right end (and vice versa in its inverted counterpart, the DNC$_3$). These states constitute two symmetry-protected topological states (one at each end), and two square-root states (both on the same end). This can be seen as the hybridization of the three states that remained on the right (or left) end after the bisection, with the zero-energy state becoming the protected zero mode, and the bonding and anti-bonding states becoming the square-root edge modes at opposite finite energies. The weak and square-root states inherit their topology from the zero modes of the DNC, as can be seen by squaring the Hamiltonian. This means the following: each of the weak and square-root states in the DNC can be seen as a superposition of a protected DNC edge state and another state. The zero modes are, in turn, protected by the hidden chiral symmetry of the model, $\tilde\sX_\dnc$ (i.e. their energy is zero as long as that symmetry is present) \cite{ZuritaHidden}.

An analogous situation occurs in the \DCSSH, but only situations (1) and (3) are possible, with no way to leave two states at each end \cite{Zurita2021}. We show the possible boundary conditions and bisections in Fig.~\ref{fig:bisec} (d-f). In both OBC cases, we find a protected zero-energy edge state at each end, and two additional square-root states at one of the ends. The square-root topological states inherit their topology from the Creutz ladder edge states (as we demonstrate in Appendix~\ref{sec:sqrtCSSH}), and the zero-energy topological states are now simultaneously protected by the non-hidden chiral symmetry $\sX_{\D 1}$ and the hidden chiral symmetry $\tilde\sX_{\D2}$. We show the \textit{genealogy} (the parent and residual model relations) of these and other related square-root topological models in Fig.~\ref{fig:Tree}. As mentioned above, the DNC genealogy is unusual, forming a loop to itself.

Interestingly, these two models are extremely uncommon in that square-root states and standard topological states can coexist in the same phase. This is only possible due to the multicellularity of their MLWFs, and could be useful in quantum information applications, given that each pair of states can provide additional information channels that can be used in a transfer \cite{Moreira2026}. By changing the OBC to have a non-integer number of unit cells (for example, ending both ends with a $J'$ link in the DNC), we can obtain square-root states at the left and the right edges at the same time.

The fact that these models have more than two sites (cavities) per unit cell is also a necessary ingredient to obtain these types of topological states, given that this, together with MLWF width, is a factor that can increase the number of Wannier functions that get bisected when severing any given link, and therefore the number of edge states that appear. It is not, however, a sufficient condition, as we can clearly see in the \xRSSH model: it has six sites per unit cell but its MLWFs are not multicellular, and so it does not get additional edge states when considering OBC. It does, however, have two square-root topological edge states. We describe them in depth in Appendix~\ref{sec:sqrtRSSH}.

\section{The quantum metric: beyond the flat-band limit} \label{sec:Omega}

The properties we have discussed so far are most clearly seen in flat-band models, but they are generalizable beyond the flat-band regime. To see this, we will step away from the $\pi$-flux case, considering instead a generic flux parameter $\phi$. The wide MLWFs survive in the dispersive case, and the many different edge states in the gap do too, in many cases. The hidden symmetry considerations also affect these dispersive models as long as those symmetries are not broken. And even if broken, the MLWFs will still be wide in a region near the hidden-symmetric regime, due to their continuity.

In the same way that the topology of each band (probed by the Zak phase $z_n$) fixes its Wannier center, band geometry determines their spatial spread. For an isolated band $n$ in $d$ dimensions, this geometry is encoded in the \textit{quantum geometric tensor} (QGT),
\begin{equation}
    \mathcal{Q}^{(n)}_{\mu\nu}(\mathbf{k}) = \bra{\partial_\mu u_{n,\mathbf{k}}}\left(\uno - P_{n,\mathbf{k}}\right)\ket{\partial_\nu u_{n,\mathbf{k}}} = g^{(n)}_{\mu\nu}(\mathbf{k}) - \frac{i}{2} F^{(n)}_{\mu\nu}(\mathbf{k}), \label{eq:QGT}
\end{equation}
where $P_{n,\mathbf{k}} = \ket{u_{n,\mathbf{k}}}\bra{u_{n,\mathbf{k}}}$ is the band projector, its real symmetric part $g^{(n)}_{\mu\nu}(\mathbf{k}) = \mathrm{Re}\,\mathcal{Q}^{(n)}_{\mu\nu}(\mathbf{k})$ is the \textit{quantum metric}, and its antisymmetric imaginary part $F^{(n)}_{\mu\nu}(\mathbf{k})  = \partial_\mu \sA_{n,\nu} - \partial_\nu \sA_{n,\mu}$ is the \textit{Berry curvature}.

In 1D, with only a single momentum coordinate ($\mu = \nu \equiv k$), the Berry curvature vanishes ($F^{(n)}_{kk} = 0$), so the QGT reduces to the scalar quantum metric:
\begin{equation}
    g_n(k) \equiv \mathcal{Q}^{(n)}_{kk}(k) = \bra{\partial_k u_{n,k}}\partial_k u_{n,k}\rangle - \sA_{n,k}^2.
\end{equation}
Note that the Berry connection $\sA_{n,k}$ can still produce a nontrivial Zak phase around the non-contractible Brillouin zone.

The real-space \textit{Wannier spread} (the position variance $\langle j^2\rangle_n - \langle j\rangle_n^2$, in units of the lattice constant squared) of a Wannier function in band $n$ is then given by \cite{Gao2026}:
\begin{equation}
    \Omega_n = \frac{1}{2\pi}\left[ \oint_{\mathrm{BZ}} g_n(k)\,dk + \oint_{\mathrm{BZ}}\left(\sA_{n,k}-\overline{\sA_n}\right)^2 dk\right], \label{eq:Omega}
\end{equation}
where $\overline{\sA_n}$ is the Brillouin-zone average of the Berry connection. Note that we compute this quantity in Basis I, using only the unit-cell index $j$ rather than the internal site coordinates $\alpha$. This choice is the best option for diagnosing multicellularity.

The first term in Eq.~\eqref{eq:Omega}, which we denote $\tilde\Omega_n = \frac{1}{2\pi}\oint_{\mathrm{BZ}} g_n(k)\,dk$, is the \textit{gauge-invariant Wannier spread} (or integrated quantum metric), whereas the second term is gauge-dependent and can always be made to vanish by choosing a parallel-transport gauge with constant $\sA_{n,k} = \overline{\sA_n}$. Both terms are non-negative, so $\tilde\Omega_n$ gives the minimal Wannier spread, i.e., the squared width of the MLWFs in band $n$.

In Basis I, the minimal spread $\tilde\Omega_n$ vanishes if and only if $g_n(k) = 0$ for all $k$, which occurs precisely when $P_{n,k}$ is $k$-independent and the MLWF is confined to a single unit cell. An ordinary OAL, such as the topological SSH chain, has $\tilde\Omega_n > 0$ in its standard unit cell, yet attains $\tilde\Omega_n = 0$ after a half-cell shift (or is adiabatically connected to a model that does)\footnote{Every unicellular model can be deformed while respecting its symmetries and gaps into a limit with MLWFs completely localized inside a single unit cell (possibly using an alternative unit-cell choice). In that limit, the fully dimerized limit in the SSH chain case, $\tilde\Omega_n = 0$.}. In contrast, a compact flat-band MLWF spanning more than $M$ physical sites guarantees $\tilde\Omega_n > 0$ under every possible primitive unit-cell choice.

As can be intuitively expected, the Zak phase $z_n \in (-\pi,\pi]$ of a band imposes a lower bound on its integrated quantum metric. A topological band with $z_n = \pi$ has to twist around at least once\footnote{We are excluding twists of the global phase here, which is what $z_n$ actually measures, because $g_n(k)$ is blind to these. However, Hilbert spaces have an inherent twist to them that forces non-trivial Bloch bundles to also twist in the rest of the coordinates: it is impossible to enforce a twist on the Bloch bundle that only affects its global phase coordinate. For example, in a chiral two-band model, the Bloch states of the band are guaranteed to rotate once on the chiral plane of the model if $z_n =\pi$ (and this is measured by the winding number). In models with more bands, and in non-chiral models, similar constraints exist.}, imposing a minimum geometric variation on the Bloch bundle along the BZ \cite{Pai2026}:
\begin{equation}
    \tilde\Omega_n \geq \left(\frac{z_n}{2\pi}\right)^2. \label{eq:LowBound}
\end{equation}
where $-\pi<z_n\leq\pi$. This lower bound only takes into account the geometry and topology of the $n$-th band. In a multi-band model with symmetries, all of the Wannier functions will also need to satisfy additional symmetry constraints. As we have seen above, hidden symmetries (both crystalline and chiral) force these MLWFs (compact or not) to extend over several unit cells, therefore increasing $\tilde\Omega_n$ over this minimal value.

We can see this if we plot the integrated quantum metric as a function of some parameters for each model, as we do in Fig.~\ref{fig:Omega}. We choose regions that preserve the topology of the flat-band limit, as shown by the Zak phases of the bands, also shown. See Appendix~\ref{sec:OmegaComp} for details on the numerical calculation.

As can be seen in the figure, the flat-band limit ($\phi=\pi$) minimizes $\tilde \Omega_n$ inside a given topological phase. Stepping into the dispersive regime ($\phi\neq\pi$) adds exponential tails to the MLWFs and increases $\tilde\Omega_n$. This confirms both that the flat-band limit serves as the maximally localized benchmark of the phase and that the multicellular effects we discuss persist well beyond flat-band models. Note the value of $\tilde\Omega_n$ also diverges at topological phase transitions involving the $n$-th band, as studied in \cite{DeSousa2023}. Essentially, this is required for the Zak phase to change value at those points.

A large value of the integrated quantum metric indicates the Wannier functions must be wide, therefore overlapping with one another spatially. This, in turn, ensures that enough Wannier functions get bisected by the OBC boundary so that they can create the number of orthogonal bound states that the model has. Note that all edge states are taken into account here, even those that do not satisfy the usual bulk-boundary correspondence. When all edge states do satisfy that correspondence, the integrated quantum metric can coincide with its lower bound in Eq.~\eqref{eq:LowBound}. This is the case at $\phi=\pi$ in the DNC$_1$ [see Fig.~\ref{fig:Omega} (c)], where each MLWF is split symmetrically across the unit-cell boundary ($z_n = \pi$) and the weak end modes in gaps I and III match the quantized gap Zak phases $\sZ_1 = \sZ_3 = \pi$ (while $\sZ_2 = 0$ in the empty central gap).

The DNC$_2$, with different boundary conditions\footnote{The two DNC models are identical if we consider periodic boundary conditions (and so are their Wannier functions), but what changes between them is the unit cell choice. Given that $\Omega_n$ only sees the unit cell coordinate $j$ and not the inner coordinate $\alpha$, the results are different for each. This is related to the use of the so-called Basis I when taking the Fourier transform of the states \cite{Zurita2021,Bena2009,Cayssol2021,Dias2022}.}, always exceeds the lower bound set by Eq.~\eqref{eq:LowBound} [see Fig.~\ref{fig:Omega} (d)], because the Zak phase does not account for the square-root topological states that are present there. This shows that the integrated quantum metric, being a geometric quantity, can help make a more complete assessment of the number of edge states of the model than the Zak phase, which is blind to edge states that do not satisfy the bulk-boundary correspondence (like the non-symmetry-protected edge states in square-root TIs). In any case, note that a large value of $\tilde\Omega_n$ is only a prerequisite to produce a high number of edge states, not an invariant in itself.

\begin{figure}[!tph]
\mbox{%
\includegraphics[width=0.85\columnwidth]{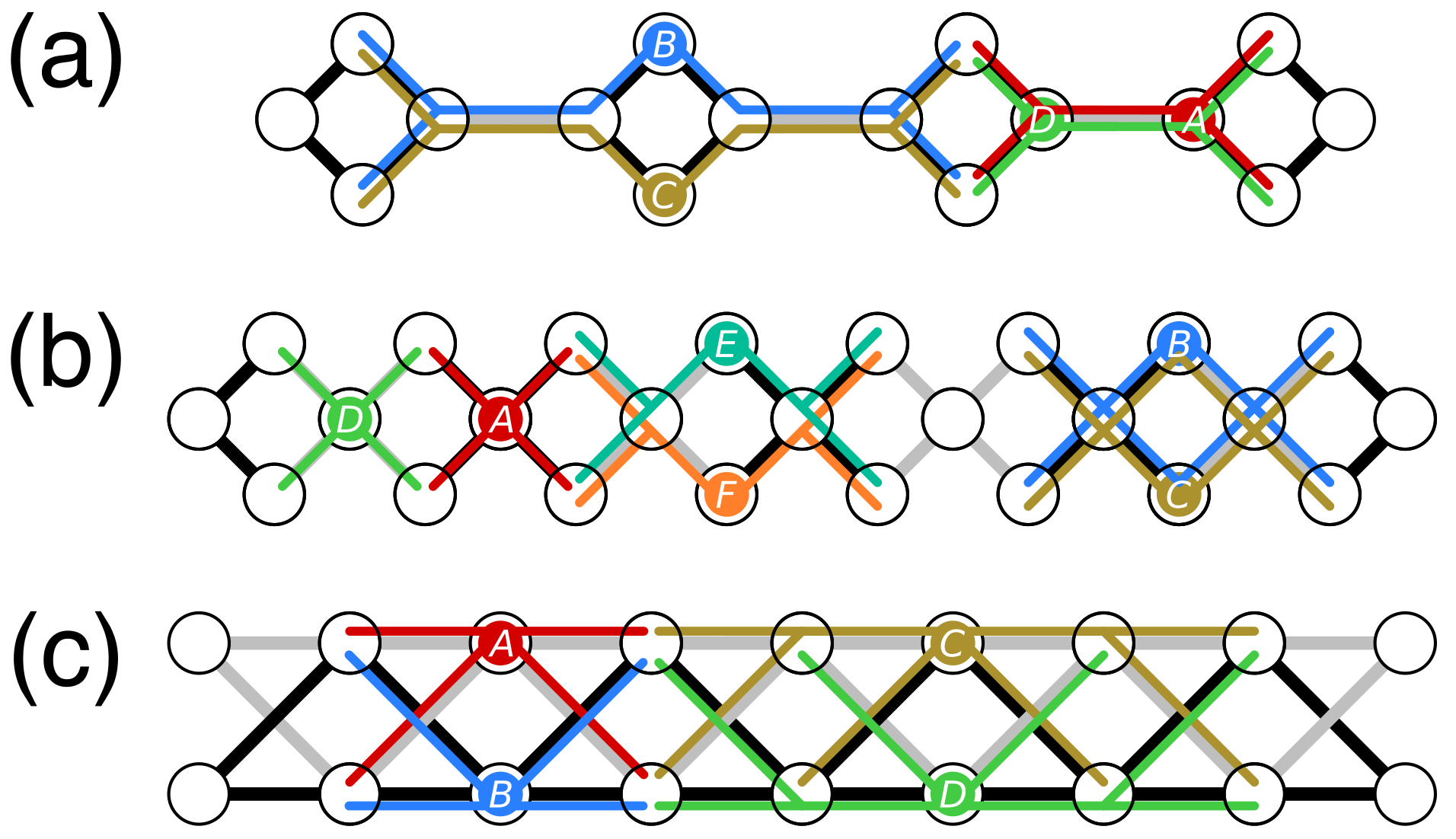}%
}\caption{Aharonov-Bohm cages for each type of bulk site in (a) the DNC, (b) the \xRSSH model and (c) the \DCSSH ladder. All sites visited by each colored line are inside the cage.
\label{fig:cages}}
\end{figure}

\section{Complex localization dynamics} \label{sec:ABC}
We will now return to the flat-band regime of the models ($\phi=\pi$) in order to study their unusual localization dynamics.
\subsection{Large AB cages}
\begin{figure}[!tph]
\mbox{%
\includegraphics[width=\columnwidth]{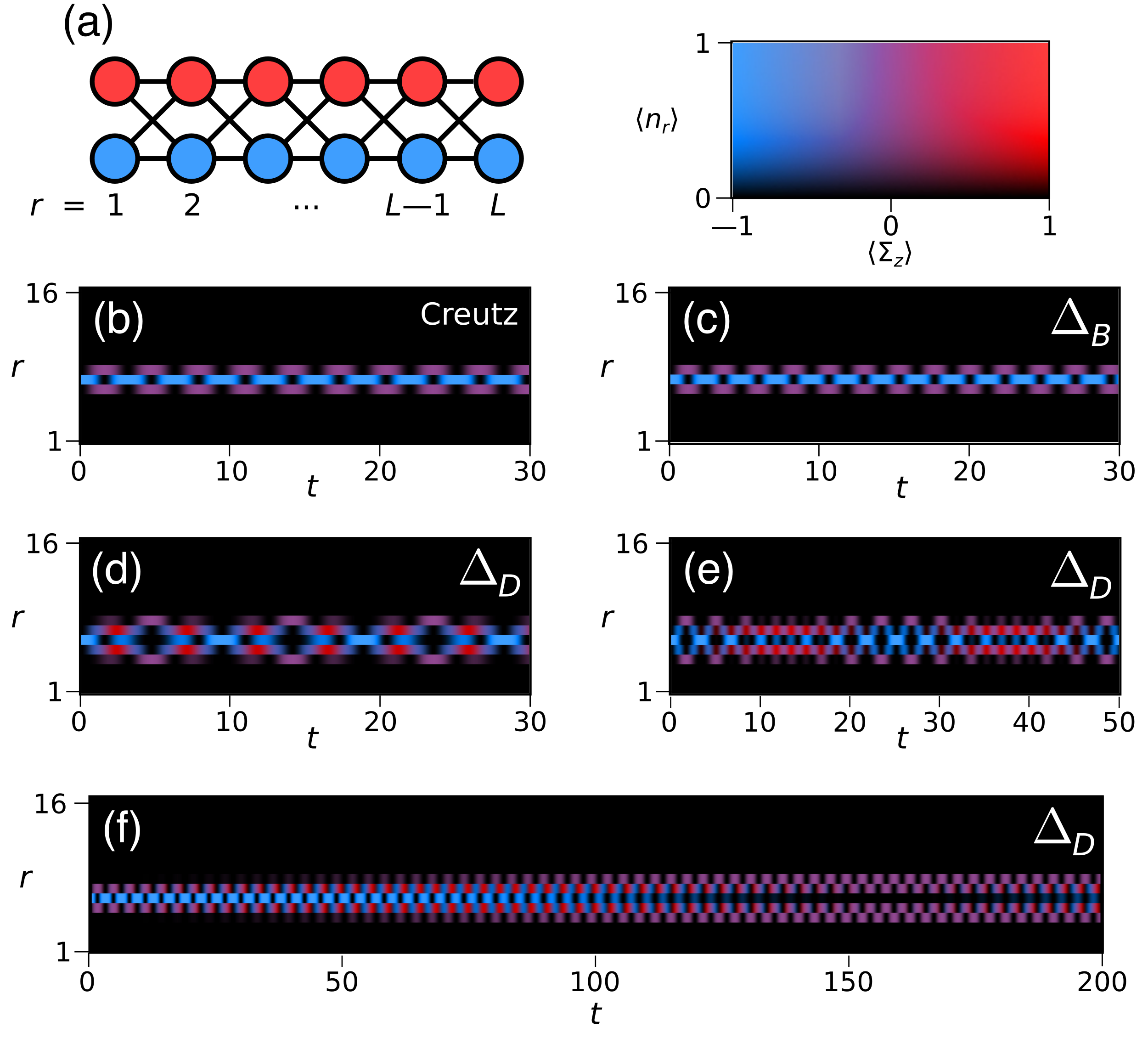}%
}\caption{AB caging dynamics in the Creutz and \DCSSH. (a) Colormap used for the expected site occupation $n_r$, where $r$ is the site index, and expected pseudospin $\S_z=\uno_2\otimes\s_z$ (or $\s_z$ for the Creutz ladder). The states with pseudospin $\pm 1$ correspond to a particle completely located on the upper/lower leg of the ladder, respectively. (b) Localization dynamics in the Creutz ladder with $J=1$, with only one frequency and reaching only the first neighbors of the initial site (which is located on the lower leg). (c-f) Different periodic AB caging dynamics in the \DCSSH ladder. The behavior for an initial site of type $B$, shown in (c), or of type $A$, is analogous to that of the Creutz ladder. If the initial site is $D$ (or $C$), multichromatic dynamics can be observed. Subfigures (c,d) have $J=2J'=2/3$ and a period of $ 3\p\simeq 9.42$, (e) has $J=15J'=15/16$ and a longer period of $ 16\pi\simeq 50.27$ and (f) has $J=0.505$ and $J'=0.495$, with a much longer period of $200\pi\simeq 628.32$. The latter case shows a phenomenon analogous to a beat pulse, due to the similarity of $J$ and $J'$.
\label{fig:DeltaCaging}}
\end{figure}

Bipartite models with half a magnetic flux quantum through each plaquette, like the $\pi$-flux DNC and $\D$CSSH models, sometimes exhibit a type of magnetically-induced localization dynamics called Aharonov-Bohm (AB) caging. Simpler models, like the rhombus chain \cite{Vidal1998,Mukherjee2018,Pelegri2019a,Pelegri2019b} or the Creutz ladder \cite{Zurita2019}, present a monochromatic (i.e. with a single frequency), short-range version of this effect [see Fig.~\ref{fig:DeltaCaging} (b)]. If a particle is initially placed in a single site, it will perform a breathing motion between that site and others nearby, completely returning to its initial state periodically. The sites the particle visits form the AB cage associated with the initial site.

The cage associated with a given site can be predicted by looking at the compact eigenstates that overlap with it \cite{Marques2024}. All sites participating in those states will, in general, belong to the cage of the original site, unless destructive interference inhibits access to them.

These compact eigenstates are none other than the MLWFs we have discussed in Section~\ref{sec:models}, so they are greatly affected by the symmetries of the model. If these symmetries are hidden, they will spread out the MLWFs over several unit cells, and therefore also enlarge the AB cages of the model (at least, for some of its sites). We show the AB cages for the studied models in Fig.~\ref{fig:cages}. The models with hidden symmetries (the DNC and the $\D$CSSH ladder) have wider cages than those without, i.e. the \xRSSH chain or the other CSSH ladders (see Appendix~\ref{sec:CSSHABC}). This means that the particles travel a longer distance before returning to the initial site (i.e. their cage is enlarged), as shown in Figs.~\ref{fig:DeltaCaging},~\ref{fig:torus} and~\ref{fig:DNCcaging}.

\subsection{Multichromatic dynamics and quasiperiodicity} \label{sec:Mw}
This combines with another interesting phenomenon, which is the multichromaticity of the localization dynamics in the studied models. This effect is caused by the different hopping amplitudes $J$ and $J'$, which induce two different natural frequencies in each of the models.

In the \xRSSH and the \DCSSH, these two frequencies are $\w_1=2J$ and $\w_2=2J'$, and therefore the dynamics will be periodic as long as the ratio $J/J'$ is a rational number. Then, the period of the movement is the least common multiple of the periods associated with each frequency:
\begin{equation}
    T=\textrm{LCM}\left(\frac {\p}{J},\frac {\p}{J'}\right).
\end{equation}
For example, if $J/J'=P/Q$, with coprime $P,Q\in\dN$, the period is $T=\p P/J=\pi Q/J'$. We show some examples of periodic AB caging dynamics in the \DCSSH in Fig.~\ref{fig:DeltaCaging}.

On the other hand, if $J/J'$ is irrational, the two natural motions of the model will never synchronize again, and the system cannot return to the initial state under time evolution. This type of movement is called quasiperiodic. In a similar model, the so-called $\hgls$CSSH ladder, the caging can still be multichromatic, but the model is not multicellular and the AB cages are therefore smaller. We explore this in Appendix~\ref{sec:CSSHABC}.

Under a quasiperiodic time evolution, the trajectory of the system will densely cover a particular manifold inside its state space. For example, in the \xRSSH, a particle initially localized in site $|\psi(0)\kt=|2,B\kt$ undergoes the following time evolution:
\begin{align}
&|\psi(t)\kt = |x,y\kt \equiv\;
  \frac{1}{4}(\cos x - 1)\left(i|1,E\kt + |1,F\kt\right)
  + \frac{iq}{2}\sin x\,|2,A\kt \nonumber\\
&+ \frac{1}{4}(\cos x + \cos y + 2)|2,B\kt
  + \frac{i}{4}(\cos x - \cos y)|2,C\kt \nonumber\\
&+ \frac{iq^*}{2}\sin y\,|2,D\kt
  + \frac{1}{4}(\cos y - 1)\left(-i|2,E\kt + |2,F\kt\right),
\label{eq:xy}
\end{align}
where $q=(1+i)/\sqrt{2}$, $x=2Jt$ and $y=2J't$.

This kind of time evolution corresponds to the upper and lower sites of the model, while the central sites only have monochromatic AB caging up to their nearest neighbors. If the ratio between the two natural frequencies of the model, $\w_1/\w_2=J/J'$, is irrational, then we can find a time $t$ for which the quantities $x$ and $y$ take any two arbitrary values ($\textrm{mod } 2\p$). Time evolution will take the system arbitrarily close to any desired state $|x,y\kt$ in the torus described by $x,y\in(-\pi,\pi]$.

\begin{figure}[!tph]
\mbox{%
\includegraphics[width=\columnwidth]{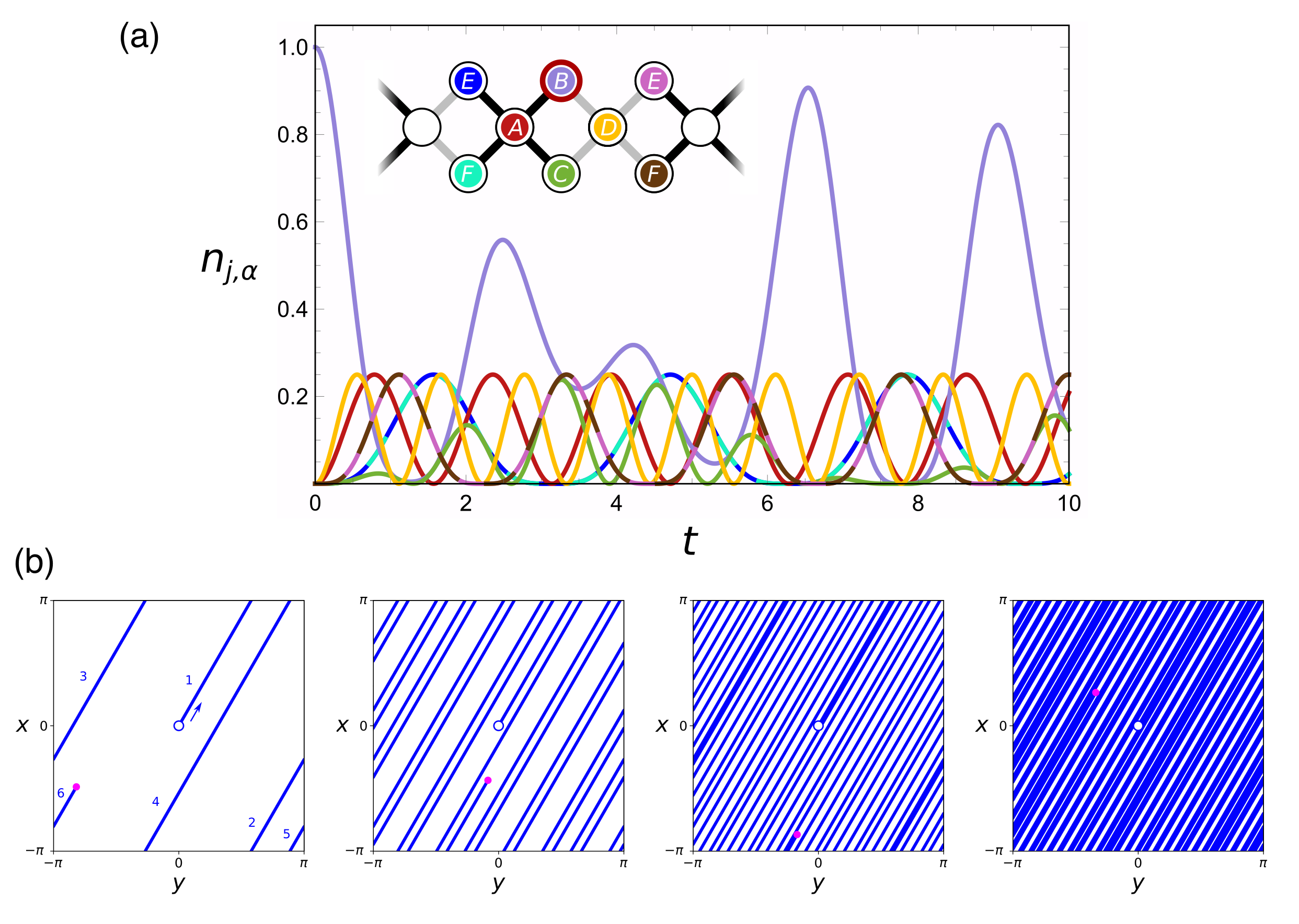}%
}\caption{(a) Time evolution of site occupation $n_{j,\a}$ in the \xRSSH with $J=1,J'=\sqrt{3}$. The initial site (marked in a red outline) is a $B$ site, and the dynamics is quasiperiodic. The color code is shown in the inset. Graph lines are dashed when they overlap. (b) The same time evolution, now in the $x=2Jt,y=2J't$ torus, for final times of 5, 25, 50 and 100, respectively. The initial state is at the center, and the final state is shown in pink. Each point in the torus corresponds to a state of the system, as per Eq.~(\ref{eq:xy}), and all points will be visited eventually.
\label{fig:torus}}
\end{figure}

We represent this in Fig.~\ref{fig:torus} for $J=1,J'=\sqrt{3}$, both in real space and in the $x,y$ torus\footnote{Of course, irrational numbers are impossible to represent exactly as floating-point numbers in a numerical method such as the one used in these simulations. Therefore, the quasiperiodic dynamics we observe are a result of having rational numbers with very large denominators in their irreducible fractions. However, for all practical purposes, the results found here are accurate and consistent with the expected behaviors in physical reality.} (the points at opposite sides corresponding to the same states).

\begin{figure}[!tph]
\mbox{%
\includegraphics[width=\columnwidth]{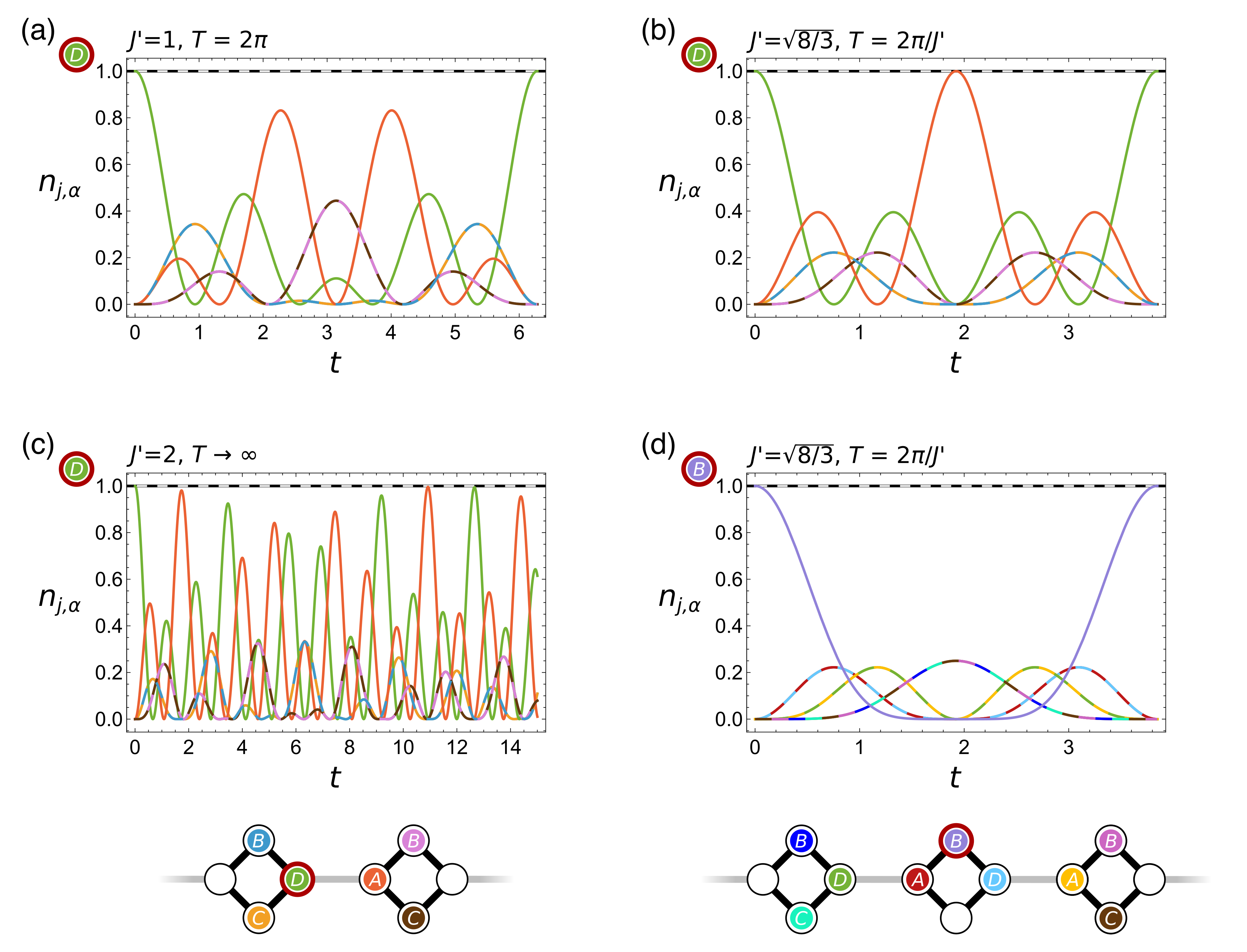}%
}\caption{Time evolution of site occupation $n_{j,\a}$ in the DNC. The initial site (marked in a red outline) is a $D$ site in (a-c), and a $B$ site in (d). We show the evolution for different values of $J'$, with $J=1$. Except in the $J=J'$ case (a), the dynamics tends to be quasiperiodic for simple $J/J'$ ratios (c). The system never returns to the initial state, and therefore the occupation of the initial site never reaches the value of 1 (shown as a dashed line) again. For periodicity to appear (b,d), the parameters need to satisfy $J'^2=8J^2/(\kp^2-1),$ with $\kp\in\dQ$. The color code is indicated below. Graph lines are dashed when they overlap.
\label{fig:DNCcaging}}
\end{figure}

It is worth emphasizing that the presence of hidden symmetries (and therefore, wide Wannier functions) often seems to be related to the existence of complex AB caging dynamics, but it is not \textit{necessary} for the appearance of multichromatic AB caging. The \xRSSH [see Fig.~\ref{fig:mlwf} (c)] and the $\hgls$CSSH ladder (see Appendix~\ref{sec:CSSHABC}) provide examples of models with that type of dynamics and without wide MLWFs.

Finally, an interesting situation arises in the DNC. The two natural frequencies of the model are not its two hopping amplitudes, but instead:
\begin{align}
    &\w_1 = J'\nonumber\\
    &\w_2 = \sqrt{8J^2+J'^2}.
\end{align}
Therefore, it is now the rationality of $\kp=\w_2/\w_1$ that determines the nature of the localization dynamics: virtually every case where $J$ and $J'$ are related by a simple factor is now quasiperiodic (e.g. the case with $J'=2J$). This removes the need for fine-tuning the parameters of the model in order to obtain quasiperiodicity. Examples of periodic cases are those with $J=J'$ or $J'=\sqrt{8/3}J$ (in general, any model with $J'^2=8J^2/(\kp^2-1)$, with $\kp\in\dQ$). We show time evolutions for the mentioned cases in Fig.~\ref{fig:DNCcaging}.

\section{Conclusions}

In this work, we have established a unified link between hidden symmetries, multicellular Wannier functions, coexisting topological edge states, and exotic Aharonov-Bohm caging in quasi-1D lattices. When a lattice hosts hidden symmetries with a periodicity larger than its primitive unit cell, its maximally localized Wannier functions are forced to extend across multiple cells. As a direct consequence, open boundary conditions bisect a larger number of Wannier functions, enabling the unusual coexistence of symmetry-protected, weak, and square-root edge modes within a single phase. Using the quantum metric, we showed that this symmetry-enforced Wannier spread (and its associated boundary physics) survives away from the fine-tuned flat-band limit, capturing geometric signatures of square-root edge states that the Zak phase alone overlooks.

In the flat-band regime, these wide MLWFs expand the spatial extent of Aharonov-Bohm cages and, when combined with staggered hoppings, give rise to exotic caging dynamics. Depending on the hopping ratio, localized wave packets exhibit long-period multichromatic revivals, beat-like pulses, or quasiperiodic dynamics that densely fill an invariant 2-torus in Hilbert space. Remarkably, in the diamond necklace chain, the nonlinear dependence of the natural frequencies on the hopping amplitudes makes quasiperiodic caging the generic behavior for simple rational hopping ratios, removing the need for fine-tuning. Through explicit counterexamples ($\times$RSSH and $\hgls$CSSH), we also clarified that while hidden symmetries enlarge the cages, staggered couplings alone suffice to generate multichromatic caging.

Our results open both fundamental and practical avenues. Conceptually, it remains an intriguing question whether hidden-symmetry-enforced multicellularity extends to higher dimensions, and whether the self-parenting loop found in the DNC genealogy is a general feature of $n$-th root topological insulators \cite{Dias2021,Marques2021}. Beyond its fundamental interest, this interplay between hidden symmetries, band geometry, and flat-band dynamics increases our understanding of topological phases and can be the starting point toward multi-channel quantum state transfer, tunable coherent delay lines, and the analog simulation of quasiperiodic dynamics and interacting flat-band dynamics. From an implementation standpoint, the models studied here require only nearest-neighbor staggered couplings and synthetic $\pi$-fluxes, ingredients already demonstrated in photonic waveguide arrays \cite{Mukherjee2018,Kremer2020,CaceresAravena2022,Viedma2024,Zhai2026}, ultracold atoms \cite{Pelegri2019b,Kang2020,Li2022,Nicolau2024}, superconducting quantum processors \cite{Martinez2023,Rosen2024}, and topolectrical circuits \cite{Wang2022,Zhou2023Circuits}.

\begin{acknowledgments}

Juan Zurita and Gloria Platero want to thank Charles Creffield and Miguel Bello for enlightening conversations. Marco D. Maceda would like to express his sincere gratitude to Carlos Sabín for his continuous support. G.P., M.D.M. and J.Z. were supported by Spain's MINECO through Grant No. PID2020-117787GB-I00 and by CSIC Research Platform PTI-001. We also acknowledge support from National Project QTP2021-03-002. J.Z. also recognizes the FPU program FPU19/03575 and financial support from the Spanish Ministry of Science, Innovation and Universities (MCIU), through the “María de Maeztu” Programme for Units of Excellence in R\&D (CEX2023-001316-M).

\end{acknowledgments}

\appendix

\section{\texorpdfstring{The \xRSSH model}{The xRSSH model}} \label{sec:xRSSH}

In this section, we describe the \xRSSH chain Hamiltonian and Wannier functions. It is an $M=6$ model described by the Hamiltonian
\begin{align} 
&\sH_\times = -J'q^*\sum_{j=1}^{N} \left(c_{j,D}^\dagger c_{j,B} + c_{j,C}^\dagger c_{j,D} + \cdag_{j,E}c_{j,D}+\cdag_{j,D}c_{j,F}  \right) \nonumber\\
&  -\!Jq^*\!\left[\sum_{j=1}^N \left(c_{j,B}^\dagger c_{j,A} + c_{j,A}^\dagger c_{j,C}\right) \!+\!\!\sum_{j=1}^{N-1}  \left(c_{j+1,A}^\dagger c_{j,E} + c_{j,F}^\dagger c_{j+1,A}\right)\right]\!
+\!h.c. \label{eq:H_xRSSH}
\end{align}
where $q=(1+i)/\sqrt{2}$ and where $c^\dagger_{j,\a}$ creates a particle in unit cell $j=1,\ldots,N$ and in the cavity with internal label $\a$.

The MLWFs of the \xRSSH are:
\begin{align}
    &|1_j^\times/6_j^\times\kt = \frac{q(|j-1,E\kt+|j,C\kt)+q^*(|j-1,F\kt+|j,B\kt)}{\sqrt{8}} + \nonumber\\
    &\phantom{|2_j^\times/5_j^\times\kt =}\pm \frac{|j,A\kt}{\sqrt{2}}, \hspace{70pt} \epsilon_{1/6} = \mp 2 J\\
    &|2_j^\times/5_j^\times\kt = \frac{q(|j,B\kt+|j,F\kt)+q^*(|j,C\kt+|j,E\kt)}{\sqrt{8}} + \nonumber\\
    &\phantom{|1_j^\times/6_j^\times\kt=} \pm \frac{|j,D\kt}{\sqrt{2}}, \hspace{70pt} \epsilon_{2/5} = \mp 2 J^\prime\\
    &|3_j^\times\kt = \frac{|j,B\kt - i|j,C\kt +i|j,E\kt -|j,F\kt}{2}, \hspace{21pt} \epsilon_3 = 0\\
    &|4_j^\times\kt = \frac{|j-1,E\kt - i|j-1,F\kt +i|j,B\kt -|j,C\kt}{2}, \hspace{7pt} \epsilon_4 = 0,
\end{align}
as shown in Fig.~\ref{fig:mlwf} (c).

\section{DNC end modes: form, relation to the MLWFs, and TQC analysis} \label{sec:TQChem}

In this section, we examine the DNC edge states, including their components in the basis of Wannier functions and their symmetry representations. As an illustrative example, it is well-known that the simplest 1D topological model, the topological SSH chain, has edge modes that are created when the two Wannier functions (each from one of the bands) that would be centered between the first and last sites in a periodic model get bisected by the end of the finite model. Given that the edge states are made up from states from the two bands, the gap needs to be closed in order for the states to disappear into the bulk, provided chiral symmetry is preserved.

In the DNC, however, the situation is much more complex. The DNC end modes in the first OBC (DNC$_1$) are:
\begin{align}
    &|\sL^{(1)}_{I/\III}\kt = \pm\frac{1}{\sqrt{2}}|1,A\kt+\frac{q^*}{2}|1,B\kt + \frac{q}{2}|1,C\kt \\
    &|\sR^{(1)}_{I/\III}\kt = \pm\frac{1}{\sqrt{2}}|N,D\kt+\frac{q}{2}|N,B\kt + \frac{q^*}{2}|N,C\kt,
\end{align}
where $\sL/\sR$ states appear on the left/right end, the superindex labels the OBC and the subindices indicate the gap in which they are located.

With the second OBC (DNC$_2$), the edge states are:
\begin{align}
    &|\sL^{(2)}_{\II}\kt = \frac{1}{\sqrt{2}}\left[|1,B\kt+i|1,C\kt   \right]  \\
    &|\sR^{(2)}_{\II}\kt = \sN_0 \left[\frac{2J}{J'}|N+1,A\kt -q|N,B\kt -q^* |N,C\kt   \right]  \\
    &|\sR^{(2)}_{I/\III}\kt = \sN_0 \left[|N+1,A\kt +\frac{J}{J'}\left( q |N,B\kt+q^*|N,C\kt\right)  \right]    \pm \frac{1}{\sqrt{2}} |N,D\kt,
\end{align}
where we use the normalization constant
\begin{align}
    \sN_0= \left[\frac{4J^2}{J'^2}+2\right]^{-1/2},
\end{align}
and where the last site of the lattice is labeled as $|N+1,A\kt$ given that we have not changed the site indexing for different OBCs. Site $|1,A\kt$ is therefore missing.

Using Eqs.~(\ref{eq:14dnc},\ref{eq:23dnc}), it can be seen that the components of the end modes above in the basis of MLWFs:
\begin{equation}
    \{|1_N^\dnc\kt,|2_N^\dnc\kt,|3_N^\dnc\kt,|4_N^\dnc\kt \} 
\end{equation}
(from the system with PBC) are:
\begin{widetext}
\begin{align}
    |\sL^{(1)}_{I/\III}\kt =& \left( \sN_1\left[ 1 \pm\frac{J'+\w_2}{2\sqrt{2}J} \right],\sN_2\left[ 1\mp\frac{J'-\w_2}{2\sqrt{2}J} \right],\sN_2\left[ 1\pm\frac{J'-\w_2}{2\sqrt{2}J} \right],\sN_1\left[ -1\pm\frac{J'+\w_2}{2\sqrt{2}J} \right] \right)   \\
    |\sR^{(1)}_{I/\III}\kt =& \left( \sN_1\left[ 1 \pm\frac{J'+\w_2}{2\sqrt{2}J} \right],\sN_2\left[ -1\pm\frac{J'-\w_2}{2\sqrt{2}J} \right],\sN_2\left[ 1\pm\frac{J'-\w_2}{2\sqrt{2}J} \right],\sN_1\left[ 1\mp\frac{J'+\w_2}{2\sqrt{2}J} \right] \right) \\
    |\sL^{(2)}_{\II}\kt = & \left( \sN_1[1+i],\sN_2[1+i],\sN_2[1+i],-\sN_1[1+i] \right)\\
    |\sR^{(2)}_\II \kt = & \sN_0\left( \sN_1\frac{-J'+\w_2}{J'} ,  \sN_2\frac{J'+\w_2}{J'} ,  \sN_2\frac{-J'-\w_2}{J'},  \sN_1\frac{-J'+\w_2}{J'}   \right)\\
    |\sR^{(2)}_{I/\III}\kt = &\sN_0 \left(\sN_1\left[ \frac{2J}{J'}+\frac{J'+\w_2 }{2J}\left(1\pm \frac{1}{\sqrt{2}\sN_0} \right)\right],
    \frac{\sN_2}{2JJ'}\left[-4J^2-J'^2\pm\frac{J'^2}{\sqrt{2}\sN_0}+J'\left( \w_2\mp\sqrt{10J^2+J'^2+\frac{(2J)^4}{J'^2}} \right) \right],\right.\nonumber\\
    &\left.\frac{\sN_2}{2JJ'}\left[4J^2+J'^2\pm\frac{J'^2}{\sqrt{2}\sN_0}+J'\left( -\w_2\mp\sqrt{10J^2+J'^2+\frac{(2J)^4}{J'^2}} \right) \right],
    \sN_1\left[ \frac{2J}{J'}+\frac{J'+\w_2 }{2J}\left(1\mp \frac{1}{\sqrt{2}\sN_0} \right)\right]  \right)
\end{align}
\end{widetext}
where $\sN_{1/2}=J(\w_2^2\pm J'\w_2)^{-1/2}$ are normalization constants.

\begin{figure}[!tph]
\mbox{%
\includegraphics[width=\columnwidth]{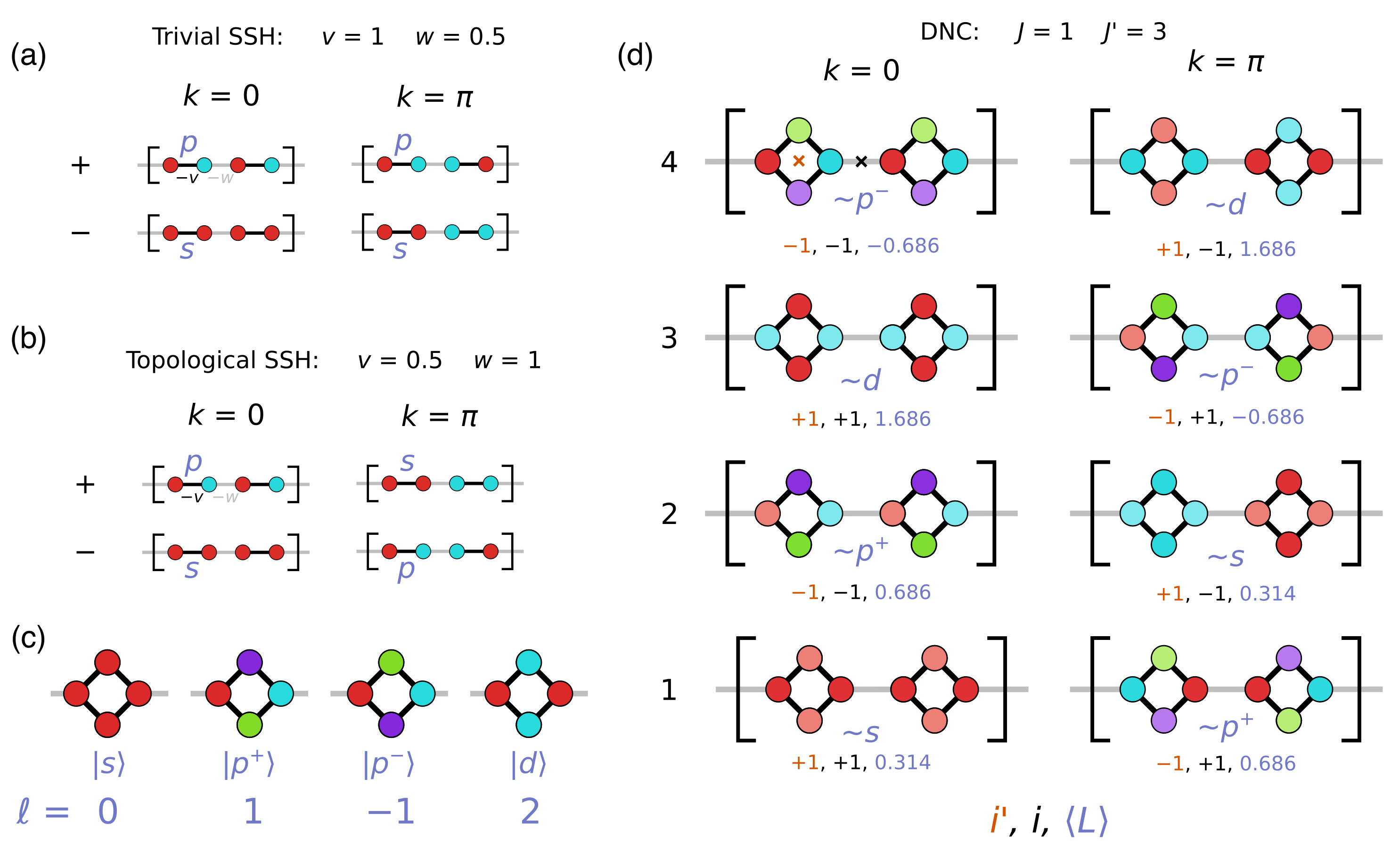}%
}\caption{(a) Bulk states of a trivial SSH chain at $k=0,\p$, represented for two unit cells. The lower ($-$) and upper ($+$) bands are composed of $s$ and $p$ orbitals (centered on the $v$ links), respectively. Longer chains have the same state, but repeated periodically and normalized. (b) Bulk states of a topological SSH chain at $k=0,\p$ for two unit cells. Each of the bands has a different orbital composition at $k=0$ and $k=\p$, due to band inversion. (c) Orbitals of the DNC, labeled by their $L$ eigenvalue, $\ell$. (d) Bulk states of the DNC for two unit cells at $k=0,\p$ for each of the four bands. Below each state we show its $\sI'$ and $\sI$ eigenvalues (the centers of inversion are shown in the figure as $\times$ marks), as well as its expectation value for $L$. The dominant component in the orbital basis is also shown below each state (it becomes the only component in the $J'\to 0$ limit). All states are normalized for two unit cells, and plotted using the legend in Fig.~\ref{fig:mlwf} (a).
\label{fig:SymIndicDNC}}
\end{figure}

In purely 1D models like the SSH chain, 1D inversion is the only non-translational crystalline symmetry present. The crystalline topology of an isolated set of bands can then be diagnosed from the inversion eigenvalues of the Bloch states at the high-symmetry momenta $k=0,\pi$ \cite{Cano2022}. Equivalently, at those points, each band of the trivial SSH chain transforms like a single unit-cell-centered orbital ($|s/p\kt = (|A\kt \pm |B\kt)/\sqrt{2}$), whereas band inversion in the topological SSH chain mixes their symmetry characters between $k=0$ and $k=\pi$ [see Fig.~\ref{fig:SymIndicDNC}(a,b)]\footnote{The bands of the topological SSH chain transform like pure $s$ or $p$ orbitals if these are instead centered at the unit-cell boundary (the inter-cell inversion center, $1b$) rather than at the center of the unit cell ($1a$); the same holds for any inversion-symmetric 1D chiral topological insulator. In strict real-space TQC \cite{Xu2024}, an unobstructed (trivial) atomic insulator requires its Wannier functions to be deformable onto Wyckoff positions occupied by actual atoms, whereas an OAL pins them to empty Wyckoff positions. In the physical SSH geometry, the two atoms sit at a general Wyckoff position away from both $1a$ and $1b$, so a single occupied band cannot be symmetrically localized on the atoms; both dimerizations are therefore filling-enforced OALs (centered at $1a$ or $1b$). Fixing a finite termination with an integer number of unit cells distinguishes them into a trivial and an obstructed phase relative to the chosen cell boundary; equivalently, collapsing all intra-cell sites onto $1a$ (i.e. using Basis I) turns $1a$ into an effective occupied site so that $1a$-centered bands appear unobstructed \cite{Fuchs2021}. This distinction corresponds to using Basis I versus Basis II for $\sH(k)$, discussed in Appendix A of \cite{Zurita2021}. Note that for multi-band fillings (such as half-filling in the DNC below), two orbitals of opposite inversion parity at an empty center $1a$ \textit{can} smoothly split onto a pair of physical atoms, yielding a genuinely unobstructed atomic limit even in Basis II.}.

The quasi-1D geometry of the DNC introduces additional crystalline symmetries described by line groups \cite{Damn2024}, in particular 2D inversion around the center of a diamond, $\sI'$. Evaluating the Bloch wave states at $k=0$ and $k=\pi$, we find that every individual band has opposite $\sI'$ eigenvalues $i'$ at $k=0$ and $k=\pi$ [shown in orange in Fig.~\ref{fig:SymIndicDNC}(d)], pinning its Wannier center to the empty inter-diamond Wyckoff position ($1b$, the $J'$ link). Thus, at single-band fillings (e.g., quarter-filling), each band is an OAL both relative to the diamond center ($1a$, in Basis I) and relative to the physical atomic positions ($\{A,D\}$ and $\{B,C\}$, in Basis II).

However, $\sI'$ eigenvalues alone cannot account for the edge states at half-filling (two occupied bands), even in DNC$_1$. Because band 1 has $(i'(0),i'(\pi))=(+1,-1)$ while band 2 has $(-1,+1)$, the occupied pair carries combined $\sI'$ eigenvalues $\{+1,-1\}$ at both $k=0$ and $k=\pi$. In real space, a pair of opposite-parity orbitals at $1a$ can be adiabatically split onto a pair of physical atoms (e.g., $A$ and $D$) without breaking $\sI'$, meaning that the half-filled symmetry data under $\sI'$ alone is irrep-equivalent to an unobstructed atomic limit in both Basis I and Basis II. Capturing the protection of the end modes therefore requires accounting for the hidden symmetries, in particular $\tilde\sX_\dnc$, via the \textit{hidden winding number} defined in \cite{ZuritaHidden}.

This same splitting mechanism clarifies the contrast with the non-interacting, half-filled $\phi=0$ diamond chain studied in \cite{Iraola2021}: at zero flux, when intra-diamond hopping dominates, the two lower bands form an even-odd pair that smoothly localizes onto the physical atoms, realizing a true unobstructed atomic insulator, and an OAL centered at $1b$ emerges only when inter-diamond hopping dominates. In our $\phi=\pi$ DNC, by contrast, magnetic interference flattens all bands and introduces hidden symmetries that keep the wide MLWFs pinned at $1b$ across all $J'/J$, giving rise to symmetry-protected, weak, and square-root edge states.

Other symmetries, like $\sI$ (2D inversion around the center of a $J'$ link) and $\tilde\sU$, provide more context about the states of the model, as we have seen in the main text. The observable 
\begin{equation}
    L=\frac{1}{2}\begin{pmatrix}
        1 & -1+i & -1-i & 1 \\
        -1-i & 1 & 1 & -1+i \\
        -1+i & 1 & 1 & -1-i \\
        1 & -1-i & -1+i & 1
    \end{pmatrix}
\end{equation}
measures the angular momentum around the diamonds and is also useful to classify the Bloch and Wannier states, even though it does not represent a lattice symmetry. We show the expected values of $\sI',\sI$ and $L$ for each band in Fig.~\ref{fig:SymIndicDNC}.

In the complementary framework of topological quantum chemistry (TQC), which refines symmetry indicators by classifying bands via elementary band representations (EBRs) induced from localized orbitals at Wyckoff positions, these 1D crystalline phases are classified as obstructed atomic insulators \cite{Iraola2021,Cano2022,Nunez2024,Damn2024,Xu2024}. A complete TQC treatment of the $\pi$-flux DNC, requiring the EBRs of the corresponding magnetic (or projective) line group, lies beyond the scope of this work. To illustrate the obstruction transparently, it is enough to construct the diamond-centered molecular orbitals [see Fig.~\ref{fig:SymIndicDNC}(c)]:
\begin{align}
    &|s_j\kt=\frac{1}{2}[|j,A\kt+|j,B\kt+|j,C\kt+|j,D\kt]\equiv|(1,0)\kt,\\
    &|p^{\pm}_j\kt = \frac{1}{2}[|j,A\kt\mp i|j,B\kt \pm i|j,C\kt-|j,D\kt]\equiv|(-1,\pm 1)\kt,\\
    &|d_j\kt=\frac{1}{2}[|j,A\kt-|j,B\kt-|j,C\kt+|j,D\kt]\equiv|(1,2)\kt,
\end{align}
where each orbital is an eigenstate of $\sI'$ and $L$ with eigenvalues $(i',\ell)$. In Fig.~\ref{fig:SymIndicDNC}(d), we indicate the dominant diamond-centered orbital component of each band at $k=0$ and $k=\pi$. Just as in the topological SSH chain, every individual band flips its inversion parity $i'$, and hence its diamond-centered orbital character, between $k=0$ and $k=\pi$. Consequently, no single band can be represented as an EBR induced from orbitals at the diamond center ($1a$, Basis I) or on the physical atomic positions (Basis II); each band is instead an obstructed atomic band with its Wannier center pinned to the empty inter-diamond Wyckoff position ($1b$).

\section{Stable and delicate multicellularity} \label{sec:StableDelicate}

The term \textit{multicellular} was introduced in the context of delicate topological insulators (DTIs) \cite{Nelson2021,Nelson2022}, and recently extended to one-dimensional chains and higher-order delicate Wannier insulators (DWIs) \cite{Guba2025}, so it is crucial to distinguish its role in this work from that in delicate topology.

In the framework of Refs.~\cite{Nelson2021,Nelson2022}, a gapped band subspace is called \textit{unicellular} if there exists a symmetry-preserving and gap-preserving continuous deformation of the Hamiltonian to a limit in which all symmetric Wannier functions are strictly supported within a single primitive unit cell (for some valid choice of unit cell). If no such deformation exists, even if the bands admit exponentially localized, locally symmetric Wannier functions, the insulator is termed \textit{multicellular}.

As discussed in \cite{Nelson2021}, a multicellular model does not have to be an obstructed atomic limit (OAL), or vice versa. An OAL might not be multicellular: the topological SSH chain, for example, has MLWFs at the unit cell boundaries, but shifting the unit cell half a lattice constant encloses each fully dimerized MLWF completely inside a primitive unit cell\footnote{Crucially, this is impossible to do in a Creutz ladder model (or in any other of our multicellular models).}. On the other hand, a multicellular model is not an OAL if its MLWFs are centered on the atomic Wyckoff position $1a$, even if it cannot be contained inside a single unit cell \cite{Nelson2021,Nelson2022,Guba2025}.

Delicate Wannier insulators (DWIs), as introduced in \cite{Guba2025}, are constructed by stacking alternating layers of lower-dimensional delicate topological models with pairwise cancelling bulk topology. Under PBC, a DWI is continuously deformable to a unicellular atomic limit, but it hosts higher-order corner or hinge modes in the gap. Quasi-1D models possess only a single crystal momentum $k$ and thus have discrete Wannier centers (related to the Zak phases $z_n$) rather than dispersing Wannier bands; consequently, our models are not DWIs.

The closest model to ours in Ref.~\cite{Guba2025} is the 1D delicate topological chain used as the building block of a 2D DWI. That model is a 1D chain with two orbitals positioned at the center of each unit cell, symmetric under spatial inversion $\sI$ and spinless time reversal $\sT$, with the real Hamiltonian $\sH(k) = h_x(k)\sigma_x + h_z(k)\sigma_z$. This Hamiltonian obeys the mutually disjoint condition: all occupied bands carry a given $\sI$ eigenvalue at both $k=0,\pi$, which is opposite to that of all unoccupied bands. This fixes the Zak phase to $z = 0\pmod{2\pi}$, so the chain is not an OAL, and forces the winding number of $(h_x(k),h_z(k))$ to be even.

In its nontrivial phase, the symmetric Wannier functions cannot be deformed so as to be contained in a single unit cell, and sharply terminated open boundaries host two in-gap end states per edge. This obstruction relies on the mutually disjoint condition, so it is \textit{delicate}: adding a single trivial band carrying the opposite $\sI$ eigenvalue to either the occupied or unoccupied subspaces trivializes the phase without closing the gap.

Our quasi-1D models are multicellular due to a fundamentally different mechanism. They do not satisfy a mutually disjoint condition, their MLWFs are multicellular due to hidden symmetries whose spatial periodicity is twice that of the lattice ($\tilde\sU$ and $\tilde\sX_\dnc$ in the DNC, $\tilde\sX_{C2}$ in the Creutz ladder, and $\tilde\sU_\D, \tilde\sX_{\D 2}$ in the \DCSSH), acting together with lattice symmetries. The resulting topological protection is \textit{stable}, described by integer-valued chiral winding numbers (standard or hidden), rather than a delicate invariant.

Note that, while these models are all OALs, their multicellularity is not an artifact of unit cell choice as in the SSH chain. In the flat-band limit, each compact MLWF occupies more physical sites than a single primitive unit cell ($6>4$ in the DNC, $5>4$ in the \DCSSH, and $4>2$ in the Creutz ladder), so it is impossible to redefine the latter to hold them inside.

As shown in Appendix~\ref{sec:TQChem} for the central gap of the DNC, the combined $\sI'$ eigenvalues of the occupied bands are $\{+1,-1\}$ at both $k=0$ and $k=\pi$. Just as in delicate models, inversion symmetry indicators become trivial, yet the hidden symmetries still force the MLWFs to be wide and generate edge states.

As shown in detail in Section~\ref{sec:Omega}, the symmetry-enforced Wannier function spread persists away from the flat-band limit $\phi\neq\pi$, as can be seen by comparing it to the lower bound imposed by the Zak phase. With open boundary conditions, bisecting these MLWFs produces richer boundary state manifolds than the unpinned end-state doublets of 1D DTIs, enabling the coexistence of several different types of topological edge states within the same bulk phase.

\section{\texorpdfstring{Square-root topology in the \DCSSH ladder}{Square-root topology in the Delta-CSSH ladder}} \label{sec:sqrtCSSH}
We will now consider the single-particle \DCSSH model with any magnetic flux $\f$, substituting every factor of $i$ in Eq.~(\ref{eq:H_DCSSH}) by $e^{i\f/2}$. This model, after squaring, can be decomposed into the following models:
\begin{align}
    &\sH_\D^2=\sH^{(\D)}_{p} + \sH^{(\D)}_{\textrm{res}},\\
    &\sH^{(\D)}_{p} = \sum_j\left\{ \left[ (J'^2e^{i\f}+J^2)|j+1,C\kt\br j,C| \right.\right.\nonumber\\
    &+(J^2e^{-i\f}+J'^2)|j+1,D\kt\br j,D|+2(J^2+J'^2)\cos\frac{\f}{2}|j,D\kt \br j,C| \nonumber\\
    &+(J'^2e^{i\f/2}+J^2e^{-i\f/2})\left( |j+1,C\kt \br j,D|+|j+1,D\kt \br j,C| \right) + h.c. \Big]\nonumber\\
    &\left.+ 2(J^2+J'^2)\left(|j,C\kt\br j,C|+|j,D\kt\br j,D|\right)\right\},\\
    &\sH^{(\D)}_{\textrm{res}} = \sum_j\left\{ \left[ J'^2(e^{i\f}+1)|j+1,A\kt\br j,A| \right.\right.\nonumber\\
    &+J^2(e^{-i\f}+1)|j+1,B\kt\br j,B|+4JJ'\cos\frac{\f}{2}|j,B\kt \br j,A|\nonumber\\
    &+2JJ'\cos\frac{\f}{2}\left( |j+1,A\kt \br j,B|+|j+1,B\kt \br j,A| \right) + h.c. \Big]\nonumber\\
    &\left.+ 4J'^2|j,A\kt\br j,A|+4J^2|j,B\kt\br j,B|\right\},
\end{align}
where the parent model is a topological $\f$-flux Creutz ladder, and the residual model is a trivial Creutz ladder due to its large vertical hopping amplitude. The gauge of these models is different from the usual one, but their fluxes are identical to that of a Creutz ladder, so they are physically equivalent.

As always, introducing OBC makes the edge states in one of the ends of the parent model (in this case, the right end) disappear due to on-site potentials. These also bring the left edge states of the parent and one state in the residual model (in the $\f=\p$ case, one of the MLWFs of the Creutz ladder) to the same energy, where they hybridize and give rise to the square-root edge states of the \DCSSH. The form of these states is provided in \cite{Zurita2021}.

\begin{figure}[!tph]
\mbox{%
\includegraphics[width=\columnwidth]{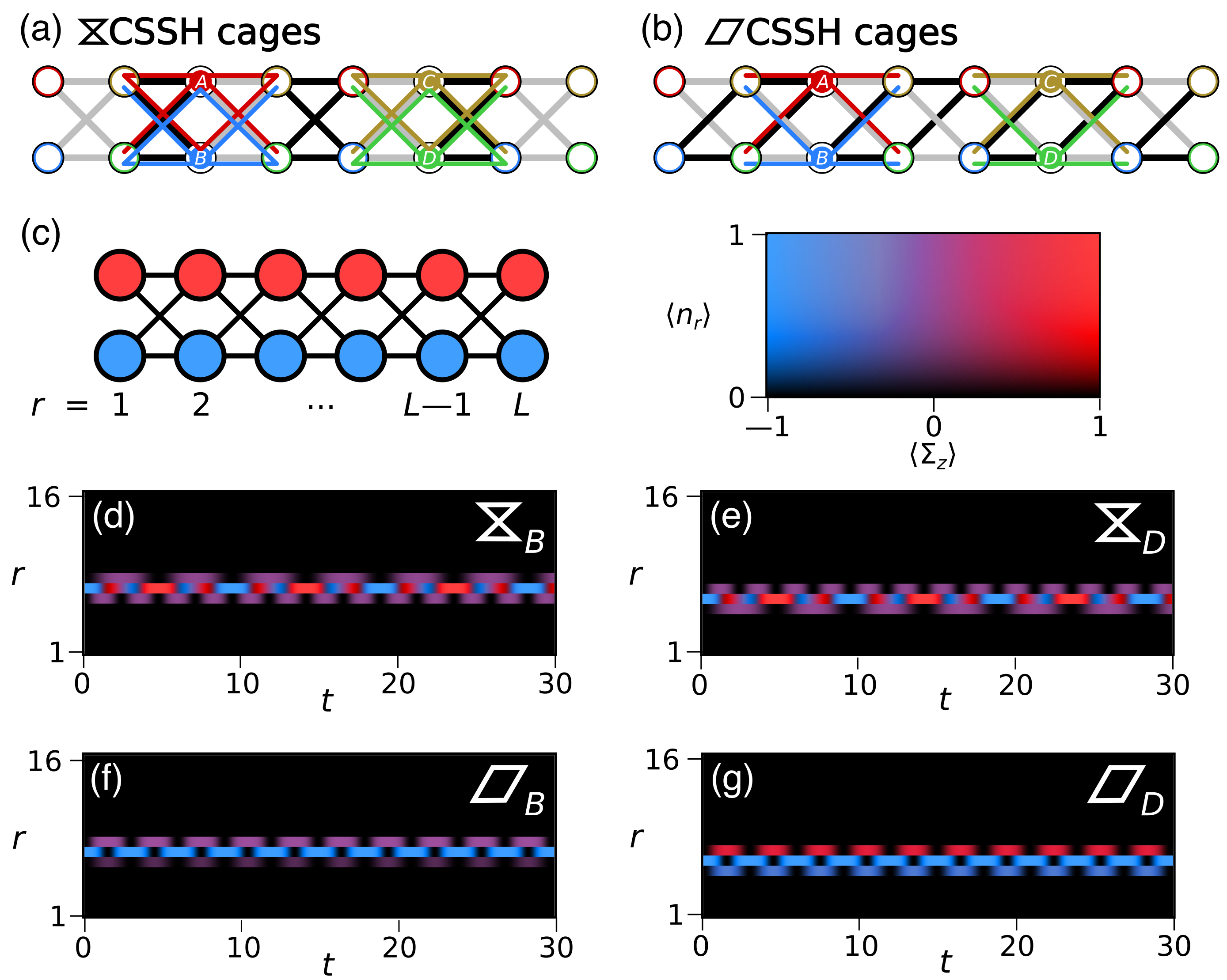}%
}\caption{(a,b) The other CSSH ladders, with their Aharonov-Bohm cages. (c) Color code for the simulations below, with red/blue representing a higher occupation on the upper/lower leg, respectively. (d,e) Time evolution for a particle located in a $B$ and $D$ site, respectively, in an $\hgls$CSSH ladder. (f,g) Time evolution for a particle located in a $B$ and $D$ site, respectively, in a $\rhomb$CSSH ladder. All simulations use $J=2J'=2/3$.
\label{fig:HglsRhomb}}
\end{figure}

\section{\texorpdfstring{Square-root topology in the \xRSSH model}{Square-root topology in the xRSSH model}} \label{sec:sqrtRSSH}
The result of squaring the single-particle periodic Hamiltonian in Eq.~(\ref{eq:H_xRSSH}) is:
\begin{align}
    &\sH^2_{\times} = \sum_{j} \bigg\{ \Big[
    J'^2 \big( -i |j,E\kt\br j,B| + i |j,F\kt\br j,C| \nonumber\\
    & + |j,F\kt\br j,B| + |j,E\kt\br j,C| \big) \nonumber\\
    &+ J^2 \big( -i |j\!+\!1,B\kt\br j,E| + i |j\!+\!1,C\kt\br j,F| \nonumber\\
    & + |j\!+\!1,B\kt\br j,F| + |j\!+\!1,C\kt\br j,E| \big) \nonumber\\
    &+ i(J^2-J'^2)\big(|j,C\kt\br j,B| + |j,E\kt\br j,F|\big) + h.c. \Big] \nonumber\\
    &+ (J^2\!+\!J'^2)\!\!\!\!\sum_{\a=B,C,E,F}\!\!\!\!|j,\a\kt\br j,\a| \nonumber\\
    &+ 4J^2|j,A\kt\br j,A| + 4J'^2|j,D\kt\br j,D| \bigg\},
\end{align}
where the parent model spans the upper and lower sites, and the residual model is formed by the spinal sites $A$ and $D$ with different potential energies, left uncoupled at $\phi=\pi$. For a generic $\phi$, the residual sites form a trivial 1D chain, see Fig.~\ref{fig:Tree}. The parent model is a Creutz-like ladder with $\pi$ magnetic flux and staggered amplitudes, called the $\hgls$CSSH ladder \cite{Zurita2021}.

With OBC, an additional on-site potential appears on the end sites ($-2J^2$ at $1,A$, $-J^2 $ at $N,E$ and $N,F$) in $\sH^2_{\times}$, making the right $\hgls$CSSH ladder edge state disappear into the bulk. The edge states of the \xRSSH are then formed by the hybridization of the left end mode of the $\hgls$CSSH ladder and site $1,A$, which are both at the same energy. Their form is identical to those in the rhombus chain, i.e.
\begin{equation}
    |\pm\kt=\frac{1}{\sqrt{2}}|1,A\kt \mp\left(\frac{q^*}{2}|1,B\kt+\frac{q}{2}|1,C\kt\right),
\end{equation}
at energies $\ve_\pm=\pm\sqrt{2}J$.

\section{Numerical calculation of the integrated quantum metric} \label{sec:OmegaComp}

In a 1D crystal, the integrated quantum metric of an isolated band $n$ can be calculated numerically as:
\begin{equation}
    \tilde\Omega_n = \frac{1}{N_k(\Delta k)^2}\sum_k \mathrm{Re}\left(1-|\Upsilon_n|^2\right), \label{eq:OmegaNum}
\end{equation}
where we have defined:
\begin{equation}
    \Upsilon_n \equiv \langle u_{n,k}|u_{n,k+\Delta k}\rangle,
\end{equation}
and $\Delta k=2\pi/N_k$, and where we have discretized the Brillouin zone into $N_k$ values, with a distance of $\Delta k$ between them.

We can obtain this expression from the first term in Eq.~\eqref{eq:Omega} by using the alternative definition for the metric tensor:
\begin{equation}
    g_n(k) = \langle \partial_k u_{n,k}|(\uno - P_{n,k})\ket{\partial_k u_{n,k}},
\end{equation}
where $P_{n,k}$ is the projector onto the target band. We note that, to first order,
\begin{equation}
    \ket{u_{n,k+dk}} \simeq \ket{u_{n,k}} +dk\ket{\partial_k u_{n,k}}.
\end{equation}
Using this, we can write:
\begin{equation}
    \bra{u_{n,k+dk}}(\uno - P_{n,k})\ket{u_{n,k+dk}} \simeq dk^2 \bra{\partial_k u_{n,k}}(\uno - P_{n,k})\ket{\partial_k u_{n,k}},
\end{equation}
given that $(\uno - P_{n,k})\ket{u_{n,k}} = 0$.

Finally, note that the projector $ P_{n,k} \equiv |u_{n,k}\rangle\langle u_{n,k}|$, so the left-hand side of the equation above equals $1 - |\Upsilon_n|^2$. If we now discretize the integral (so $\oint\frac{dk}{2\pi}\to \sum_k N_k^{-1}$ and $dk\to\Delta k$), we obtain Eq.~\eqref{eq:OmegaNum}, except for the real part operator. We add it because its argument is always real in theory, so it helps remove floating-point precision errors that would yield a small imaginary part.

\section{Multichromatic caging in other CSSH ladders} \label{sec:CSSHABC}

We will now briefly explain the localization dynamics in the other CSSH models, the hourglass ($\hgls$) and rhomboid ($\rhomb$) variants. Their names, like the delta ($\D$) CSSH ladder, reflect the shape the $J$ links form. We show them in Fig.~\ref{fig:HglsRhomb} (a,b), as well as the AB cages centered at each of the sites.

As can be seen, these models have smaller cages than the \DCSSH, due to their MLWFs not being multicellular, spanning only four sites (the number of sites inside their unit cell) \cite{Zurita2021}. However, their caging dynamics are worth mentioning, as they are more complex than the Creutz ladder dynamics. The caging in the $\hgls$CSSH model is multichromatic, as can be seen in Fig.~\ref{fig:HglsRhomb} (d,e).

On the other hand, the time evolution in the $\rhomb$CSSH ladder is monochromatic, but the relative occupation between the first neighbors of the initial site can be tuned by changing the ratio $J/J'$. If the particle starts at an $A$ or $B$ site, this makes the particle have a preference for the sites on its left or right [see Fig.~\ref{fig:HglsRhomb} (f)], while for an initial $C$ or $D$ site we can tune if the particle prefers to tunnel to the upper or lower leg of the ladder [Fig.~\ref{fig:HglsRhomb} (g)].

These exotic localization dynamics could be used to induce a controlled propagation of particles, possibly under a driving of the magnetic field. For example, if $\f$ is driven in a square-wave form in the $\rhomb$CSSH taking the values $\p$ and $-\p$, with the same period as the AB caging, then the left-moving and right-moving parts of the wavefunction can be kept moving each in one direction. By changing the ratio of $J$ and $J'$, and making use of the preferential tunneling shown in the time evolution simulations, the particle can be left in a superposition of four sites at once (the sites belonging to two unit cells, separated by any even distance), with any desired relative weights between the four of them. This could have applications in quantum control protocols.


%

\end{document}